\documentclass[preprint,showpacs,preprintnumbers,amsmath,amssymb]{revtex4}

\usepackage{graphicx}
\usepackage{ifpdf}
\ifpdf
  \usepackage{epstopdf}
\fi
\DeclareGraphicsExtensions{.eps}
\usepackage{booktabs}
\usepackage{multirow}
\usepackage{placeins}
\usepackage{capt-of}
\usepackage{hyperref}

\newcommand{\lqf}{\ell^-\bar\nu_\ell}
\newcommand{\Bf}[1]{B^-\to #1\lqf}
\newcommand{\Ks}[1]{\bar B_s^0\to K_1^+(#1)\lqf}
\newcommand{\Fp}{\Bf{f_1(1285,1420)}}
\newcommand{\Hp}{\Bf{h_1(1170,1415)}}
\newcommand{\Kp}{\Ks{1270,1400}}

\begin{document}

\title{Semileptonic $B_{(s)}$ decays to light axial-vector mesons: form factors, mixing, and interference}

\author{Dafei Hao\footnote{Email: 3377473852@qq.com},
Lan Wang\footnote{Email: 1925766356@qq.com},
Rong Fan\footnote{Email: 2754871920@qq.com},
Dianwei Ma\footnote{Email: 2228643278@qq.com},
Li Ji\footnote{Email: 1434504989@qq.com},
Jisen Li\footnote{Email: 3286999153@qq.com},
Wenqi Wang\footnote{Email: 2833356871@qq.com}, and
Yanjun Sun\footnote{Corresponding author. Email: sunyanjun@nwnu.edu.cn}}
\address{Northwest Normal University, Lanzhou 730070, China}

\begin{abstract}
We study the form factors for $B_{(s)}$ mesons decaying to light axial-vector mesons and the corresponding semileptonic decay widths using light-cone sum rules with a chiral interpolating current. At leading order in $\alpha_s$, the current removes two-particle twist-3 contributions, isolating the leading-twist transverse distribution amplitudes (DAs). Using a simplified series expansion, we extrapolate the form factors over the full physical $q^2$ region and calculate the observables for eight charged-current channels. The branching fractions for the light-lepton modes are typically of order $10^{-4}$, and transverse polarization dominates in all eight channels. The decay widths for $B$ mesons decaying to the $f_1$, $h_1$, and $K_1$ multiplets exhibit a clear interference pattern: interference enhances the width of the lighter state in each pair. The heavier $f_1(1420)$ and $h_1(1415)$ channels are strongly suppressed by destructive interference between the flavor-singlet and flavor-octet contributions, while the $K_1(1400)$ channel is suppressed by destructive interference between the $K_{1A}$ and $K_{1B}$ contributions. The corresponding heavier-to-lighter decay width ratios are $0.045$, $0.013$, and $0.730$ for $B^-\to f_1(1285,1420)\ell^-\bar\nu_\ell$, $B^-\to h_1(1170,1415)\ell^-\bar\nu_\ell$, and $\bar B_s^0\to K_1^+(1270,1400)\ell^-\bar\nu_\ell$, respectively, with $\ell=e,\mu$. The widths of the $\bar B_s^0\to K_1^+(1270,1400)\ell^-\bar\nu_\ell$ decays are particularly sensitive to the mixing angle and the $SU(3)$-breaking Gegenbauer moment $a_1^\perp(K_{1B})$.
\end{abstract}


\maketitle


\section{Introduction}
\label{sec:intro}

Exclusive charmless semileptonic decays of $B_{(s)}$ mesons provide a clean probe of the weak $b\to u$ transition and the nonperturbative dynamics of heavy-to-light hadronic currents. While the $B\to\pi\ell^-\bar\nu_\ell$ and $B\to\rho\ell^-\bar\nu_\ell$ channels are central to determinations of the Cabibbo--Kobayashi--Maskawa (CKM) matrix element $|V_{ub}|$~\cite{BallBraun1998,BallZwicky2005,BaileyEtAl2015,BelleII2025Vub}, transitions into light axial-vector mesons offer complementary information on hadronic structure because these states have a richer spin and flavor mixing pattern. In the conventional quark-model picture, the lowest axial-vector mesons form the ${}^3P_1$ and ${}^1P_1$ nonets, whose neutral nonstrange members have quantum numbers $J^{PC}=1^{++}$ and $1^{+-}$, respectively. Mixing between flavor singlet and flavor octet configurations gives rise to the $f_1(1285,1420)$ pair in the ${}^3P_1$ nonet and the $h_1(1170,1415)$ pair in the ${}^1P_1$ nonet~\cite{Yang2007,YangMixing2011,ChengMixing2012}. The strange axial-vector mesons $K_1(1270)$ and $K_1(1400)$ are mixtures of the spin-triplet $K_{1A}$ and spin-singlet $K_{1B}$ configurations~\cite{ChengMixing2012,Suzuki1993,HatanakaYang2008}. Constraints on the mixing of these axial-vector mesons have been obtained from lattice spectroscopy, measurements of $B_{(s)}^0\to J/\psi f_1(1285)$, studies of $h_1(1415)$, and phenomenological analyses of hadronic $B$ decays~\cite{DudekEtAl2011,LHCb2014F1Mixing,BESIII2018H1,ChangYaoLiu2025}, but the inferred mixing angles depend on the adopted basis convention and, in some cases, on model assumptions.

A central challenge in extracting mixing angles from semileptonic decays is that the states in each mixed system are different linear combinations of the same basis states. Depending on the relative magnitudes and signs of the basis-state contributions, constructive or destructive interference can substantially enhance or suppress the individual decay widths. Consequently, the decay widths for $B$-meson decays to mixed axial-vector mesons depend not only on the mixing angles but also on the LCDAs of the axial-vector mesons, particularly through $SU(3)$ flavor-symmetry-breaking effects. A key question is therefore to what extent ratios of semileptonic decay widths can reliably constrain the mixing angles in the presence of nonperturbative uncertainties in the LCDAs of axial-vector mesons. Addressing this question requires a quantitative decomposition of the decay widths into contributions from the individual basis states and the interference between these basis states, together with a systematic assessment of the sensitivity to the LCDA input parameters.

Theoretical studies of $B_{(s)}\to A$ form factors have employed three-point QCD sum rules~\cite{AlievSavci1999} and light-cone sum rules (LCSRs) with LCDAs of axial-vector mesons~\cite{Yang2008,SunWangHuang2012,ZengEtAl2025}, while complementary approaches include perturbative QCD~\cite{LiLuWang2009} and quark models~\cite{ChengChuaHwang2004,Verma2012,FaustovGalkin2013,KangEtAl2018}. Related studies have also addressed radiative and flavor-changing neutral-current transitions~\cite{HatanakaYang2008,DagOzpineciZeyrek2011,MomeniKhosravi2017,MomeniKhosraviFalahati2017}, as well as effects of possible new physics in semileptonic $B\to a_1\ell^-\bar\nu_\ell$ decays~\cite{ColangeloDeFazioLoparco2019,MohapatraEtAl2024}. Previous studies of charged-current decays have examined the dependence of total and polarized widths on axial-vector mixing~\cite{Yang2008}, used a chiral interpolating current to simplify the sum rules for $B\to a_1,b_1$~\cite{SunWangHuang2012}, included next-to-leading-order QCD corrections and higher-twist LCDAs of the $B$ meson~\cite{DiLiu2025}, and applied heavy-quark effective field theory to LCSRs~\cite{ZuoEtAl2026}.

The chiral-current approach is particularly suited to isolating the role of the leading-twist transverse LCDAs. At leading order in $\alpha_s$, the chosen current eliminates the two-particle twist-3 contributions. In the $SU(3)$ flavor-symmetry limit, the leading-twist transverse LCDAs of the ${}^1P_1$ and ${}^3P_1$ axial-vector mesons are symmetric and antisymmetric, respectively, under interchange of the quark and antiquark momentum fractions~\cite{Yang2007,Yang2008}. $SU(3)$ flavor-symmetry breaking introduces additional Gegenbauer moments that modify these distributions and hence the transition form factors. This framework allows us to trace how individual nonperturbative parameters affect the form factors of the basis states, the interference between these basis states, and ultimately the decay widths of the mixed states.

In this work, we calculate the $B_{(s)}\to A$ transition form factors using chiral-current LCSRs at leading order in $\alpha_s$ and at leading twist, extrapolate them over the entire physical $q^2$ region with a simplified series expansion (SSE)~\cite{ZengEtAl2025,BourrelyCapriniLellouch2009,BharuchaStraubZwicky2016}, and evaluate the semileptonic observables for eight charged-current decay channels. We focus on mixing and interference effects in $\Fp$, $\Hp$, and $\Kp$, with $\ell=e,\mu,\tau$. We decompose the integrated widths into contributions from the individual basis states and their interference. By varying the mixing angles and Gegenbauer moments separately and jointly, we examine how the ordering of the decay widths changes over the allowed input ranges and assess how reliably the width ratios can constrain the mixing angles. We further quantify the effects of the SU(3)-breaking Gegenbauer moments on the light-lepton decay widths of $\bar B_s^0\to K_1^+(1270,1400)\ell^-\bar\nu_\ell$, with $\ell=e,\mu$. In particular, we find that $a_1^\perp(K_{1B})$ has the largest impact on the heavier-to-lighter decay width ratio $\mathcal R_{K_1}$: setting this moment to zero reduces $\mathcal R_{K_1}$ from 0.730 to 0.173.

The remainder of this paper is organized as follows. Section~\ref{sec:theory} presents the form-factor definitions, sum rules, and mixing conventions. Section~\ref{sec:ff} gives the numerical inputs, form factors, and their $q^2$ dependence. Section~\ref{sec:obs} discusses the semileptonic observables, interference effects, and parameter sensitivities. Section~\ref{sec:summary} summarizes our results. Appendices~\ref{app:formfactor_results}, \ref{app:integrated_widths}, and~\ref{app:sse_coefficients} provide the form factors for selected $b\to s$ transitions at $q^2=0$, the integrated decay widths, and the remaining SSE parameters, respectively.



\section[Form factors and light-cone sum rules]
{\texorpdfstring{$B_{(s)}\to A$ form factors and light-cone sum rules}{B(s) to A form factors and light-cone sum rules}}
\label{sec:theory}

In this section, \(\bar B_q\) denotes an initial pseudoscalar
\(B\) or \(B_s\) meson containing a \(b\) quark.
We denote the four-momenta of the initial and final mesons by
\(p_B\) and \(p\), respectively. The polarization vector of the
final axial-vector meson is \(\epsilon^*\), with
\(p\cdot\epsilon^*=0\). The momentum transfer is defined as
\(q=p_B-p\). We use the Minkowski metric
\(g_{\mu\nu}=\mathrm{diag}(1,-1,-1,-1)\) and the Levi--Civita
convention \(\epsilon^{0123}=+1\) (equivalently
\(\epsilon_{0123}=-1\)).

\subsection{Form-factor definitions}
\label{subsec:ffdef}

Following the form-factor conventions of
Ref.~\cite{SunWangHuang2012}
(see also Ref.~\cite{ChengChuaHwang2004}),
we parameterize the hadronic matrix elements of the axial-vector
and vector currents as
\begin{align}
\langle A(p,\epsilon^*)|\bar q_1\gamma_\mu\gamma_5 b|\bar B_q(p_B)\rangle
={}&
-\frac{2i A(q^2)}{m_{B_q}-m_A}
\epsilon_{\mu\nu\rho\sigma}\epsilon^{*\nu}q^\rho p^\sigma,
\label{eq:ff_axial_current}
\\[1mm]
\langle A(p,\epsilon^*)|\bar q_1\gamma_\mu b|\bar B_q(p_B)\rangle
={}&
-(m_{B_q}-m_A)A_1(q^2)\epsilon^*_{\mu}
+\frac{2A_2(q^2)}{m_{B_q}-m_A}
(\epsilon^*\!\cdot q)\,p_\mu
\nonumber\\
&+(\epsilon^*\!\cdot q)q_\mu
\left[
\frac{A_2(q^2)}{m_{B_q}-m_A}
+\frac{2m_A}{q^2}\bigl(A_3(q^2)-A_0(q^2)\bigr)
\right].
\label{eq:ff_vector_current}
\end{align}
Here \(m_{B_q}\) and \(m_A\) are the masses of the initial pseudoscalar
and final axial-vector mesons, respectively, and \(q_1\) denotes the
light quark produced by the weak transition.

It is useful to introduce the equivalent form factors \(A_+\) and
\(A_-\). In terms of these, Eq.~\eqref{eq:ff_vector_current} becomes
\begin{align}
\langle A(p,\epsilon^*)|\bar q_1\gamma_\mu b|\bar B_q(p_B)\rangle
={}&
-(m_{B_q}-m_A)A_1(q^2)\epsilon^*_{\mu}
+\frac{2A_+(q^2)}{m_{B_q}-m_A}
(\epsilon^*\!\cdot q)\,p_\mu
\nonumber\\
&+\frac{A_+(q^2)+A_-(q^2)}{m_{B_q}-m_A}
(\epsilon^*\!\cdot q)q_\mu .
\label{eq:AplusAminus_definition}
\end{align}
The two parameterizations are related through
\begin{align}
A_2(q^2)&=A_+(q^2),
\label{eq:A2_Aplus}
\\
A_0(q^2)&=
\frac{m_{B_q}-m_A}{2m_A}A_1(q^2)
-\frac{m_{B_q}+m_A}{2m_A}A_+(q^2)
-\frac{q^2}{2m_A(m_{B_q}-m_A)}A_-(q^2),
\label{eq:A0_general_relation}
\end{align}
where \(A_3(q^2)\), appearing in Eq.~\eqref{eq:ff_vector_current}, is
given by
\begin{equation}
A_3(q^2)=
\frac{m_{B_q}-m_A}{2m_A}A_1(q^2)
-\frac{m_{B_q}+m_A}{2m_A}A_2(q^2).
\label{eq:A3_definition}
\end{equation}
Thus \(A_3(q^2)\) is an auxiliary form factor fixed by \(A_1(q^2)\) and
\(A_2(q^2)\), not an independent function. The absence of a kinematic
singularity at \(q^2=0\) requires
\begin{equation}
A_3(0)=A_0(0).
\label{eq:A0A3_constraint}
\end{equation}
The same definitions apply to both \(q_1=u\) and \(q_1=s\) currents.

\subsection{Chiral-current correlation function}
\label{subsec:correlator}

To calculate the \(B_{(s)}\to A\) transition form factors defined in
Sec.~\ref{subsec:ffdef}, we consider the following
correlation function between the vacuum and an axial-vector meson with a chiral
interpolating current~\cite{SunWangHuang2012,KhodjamirianMelicWang2024}:
\begin{align}
\Pi_\mu(p,q)
={}& i\int d^4x\,e^{iq\cdot x}
\langle A(p,\epsilon_\perp^*)|
T\bigl\{
\bar q_1(x)\gamma_\mu(1-\gamma_5)b(x),
\bar b(0)i(1+\gamma_5)q_2(0)
\bigr\}|0\rangle .
\label{eq:chiral_correlator}
\end{align}
Here \(q_2\) denotes the spectator-quark flavor in the initial
\(B_q\) meson, and the axial-vector meson is transversely polarized. For the correlator in Eq.~\eqref{eq:chiral_correlator}, the two-particle twist-3 LCDAs do not contribute at leading order in \(\alpha_s\). In the leading-twist approximation, the sum rules thus depend only on the transverse LCDA
\(\Phi_\perp(u,\mu)\)~\cite{SunWangHuang2012}.

On the hadronic side, we insert a complete set of states coupled to
the chiral interpolating current. Isolating the pseudoscalar
\(B_q\)-meson ground-state pole as in Ref.~\cite{SunWangHuang2012},
we obtain
\begin{equation}
\begin{aligned}
\Pi_{\mu}^{\mathrm{had}}(p,q)
={}&\Bigg[
 -(m_{B_q}-m_A)A_1(q^2)\,\epsilon_{\perp\mu}^{*}
\\
&\quad +\left(
 \frac{A_2(q^2)}{m_{B_q}-m_A}
 +2m_A\frac{A_3(q^2)-A_0(q^2)}{q^2}
 \right)(\epsilon_{\perp}^{*}\!\cdot q)\,q_{\mu}
\\
&\quad +\frac{2A_2(q^2)}{m_{B_q}-m_A}
 (\epsilon_{\perp}^{*}\!\cdot q)\,p_{\mu}
\\
&\quad +\frac{2iA(q^2)}{m_{B_q}-m_A}
 \epsilon_{\mu\nu\rho\sigma}\epsilon_{\perp}^{*\nu}q^{\rho}p^{\sigma}
 \Bigg]
 \frac{m_{B_q}^{2}f_{B_q}}
 {\bigl[m_{B_q}^{2}-(p+q)^{2}\bigr](m_{q_2}+m_b)}
\\
&\quad +\frac{1}{\pi}\int_{s_0}^{\infty}\!ds\,
 \frac{\rho_{\mu}^{\mathrm{h}}(s)}{s-(p+q)^{2}}\,,
\end{aligned}
\label{eq:hadronic_representation}
\end{equation}
where \(p_B=p+q\), \(s_0\) is the effective continuum threshold, and
\(\rho_\mu^{\mathrm{h}}(s)\) denotes the hadronic spectral density
of higher resonances and continuum states.
The \(B_q\)-meson decay constant is defined by
\begin{equation}
\langle \bar B_q(p_B)|\bar b i\gamma_5 q_2|0\rangle
=\frac{m_{B_q}^2 f_{B_q}}{m_b+m_{q_2}}.
\label{eq:B_decay_constant}
\end{equation}
The scalar part of the chiral interpolating current couples to
\(0^+\) states.
Their contributions are included in the higher-state and continuum
term~\cite{SunWangHuang2012}.

On the QCD side, the correlation function can be expanded near the
light cone for sufficiently large spacelike virtuality \(-p_B^2\).
By contracting the \(b\)-quark fields at leading order and using the
transverse projector of the axial-vector meson, we obtain~\cite{Yang2007,SunWangHuang2012}
\begin{align}
\Pi_\mu^{\rm OPE}(p,q)
={}& f_A^\perp
\int_0^1 du\,
\frac{\Phi_\perp(u,\mu)}
{m_b^2-(q+up)^2}
\Bigl[
2p\!\cdot(q+up)\,\epsilon^*_{\perp\mu}
-2(\epsilon_\perp^*\!\cdot q)p_\mu
\nonumber\\
&\hspace{42mm}
-2i\epsilon_{\mu\nu\rho\sigma}
\epsilon_\perp^{*\nu}q^\rho p^\sigma
\Bigr].
\label{eq:OPE_leading_twist}
\end{align}
To derive the light-cone sum rules, we use quark--hadron
duality~\cite{ShifmanVainshteinZakharov1979,ColangeloKhodjamirian2000,SunWangHuang2012} to model the
higher-state contribution above the effective continuum threshold
\(s_0\). We then perform a Borel transformation in \(p_B^2\) with
Borel parameter \(M^2\).

\subsection{Light-cone distribution amplitudes and sum rules}
\label{subsec:lcsr}

The QCD representation in Eq.~\eqref{eq:OPE_leading_twist} involves
the leading-twist transverse LCDA \(\Phi_\perp(u,\mu)\) of the
axial-vector meson. To evaluate the sum rules, we expand this LCDA
in Gegenbauer polynomials~\cite{Yang2007,Yang2008}:
\begin{equation}
\Phi_\perp(u,\mu)=
6u\bar u
\left[
 a_0^\perp(\mu)
 +\sum_{n=1}^{\infty}
 a_n^\perp(\mu)
 C_n^{3/2}(2u-1)
\right],
\qquad \bar u\equiv 1-u,
\label{eq:Phi_perp_Gegenbauer}
\end{equation}
where \(C_n^{3/2}\) are Gegenbauer polynomials. Following the LCDA
convention of Refs.~\cite{Yang2007,Yang2008}, \(u\) denotes the
light-cone momentum fraction carried by the quark \(q_1\).
In the flavor-\(SU(3)\) limit, the transverse LCDA is antisymmetric
under \(u\leftrightarrow\bar u\) for the \(^3P_1\) states and symmetric
for the \(^1P_1\) states. Therefore, only odd Gegenbauer moments
contribute for the \(^3P_1\) states, while only even moments contribute
for the \(^1P_1\) states. In this limit, the normalization conditions
are~\cite{Yang2007,Yang2008}
\begin{equation}
\int_0^1du\,\Phi_\perp(u)=0
\quad (^3P_1),
\qquad
\int_0^1du\,\Phi_\perp(u)=1
\quad (^1P_1).
\label{eq:Phi_perp_normalization}
\end{equation}
For strange axial-vector mesons, \(SU(3)\) breaking can lead to
nonzero values of Gegenbauer moments that vanish in the symmetry limit.
The numerical values of the transverse decay constants and Gegenbauer
moments are given in Sec.~\ref{sec:inputs}.

We match the hadronic representation in Eq.~\eqref{eq:hadronic_representation}
with the QCD representation in Eq.~\eqref{eq:OPE_leading_twist}.
Following the chiral-current derivation of Ref.~\cite{SunWangHuang2012},
we obtain the following light-cone sum rules after continuum subtraction
and Borel transformation, with the \(A_0\) relation discussed below:
\begin{align}
A(q^2)
&=-\mathcal N_A\,(m_{B_q}-m_A)I_0(q^2),
\label{eq:LCSR_A}
\\
A_1(q^2)
&=-\frac{\mathcal N_A}{m_{B_q}-m_A}I_1(q^2),
\label{eq:LCSR_A1}
\\
A_2(q^2)
&=-\mathcal N_A\,(m_{B_q}-m_A)I_0(q^2),
\label{eq:LCSR_A2}
\\
A_3(q^2)
&=-\frac{\mathcal N_A}{2m_A}I_1(q^2)
+\frac{\mathcal N_A}{2m_A}
 (m_{B_q}^2-m_A^2)I_0(q^2),
\label{eq:LCSR_A3}
\\
A_0(q^2)
&=-\frac{\mathcal N_A}{2m_A}I_1(q^2)
+\frac{\mathcal N_A}{2m_A}
 (m_{B_q}^2-m_A^2-q^2)I_0(q^2).
\label{eq:LCSR_A0}
\end{align}

To simplify the sum rules, we define a common factor \(\mathcal N_A\)
and two integrals \(I_0(q^2)\) and \(I_1(q^2)\) as follows:
\begin{align}
\mathcal N_A
&\equiv
\frac{(m_b+m_{q_2})f_A^\perp}
     {m_{B_q}^2 f_{B_q}},
\label{eq:NA_definition}
\\
I_0(q^2)
&\equiv
\int_{\Delta}^{1}du\,
\frac{\Phi_\perp(u,\mu)}{u}
\exp\!\left[\frac{m_{B_q}^2-s(u,q^2)}{M^2}\right],
\label{eq:I0_definition}
\\
I_1(q^2)
&\equiv
\int_{\Delta}^{1}du\,
\frac{\Phi_\perp(u,\mu)}{u}
\frac{m_b^2-q^2+u^2m_A^2}{u}
\exp\!\left[\frac{m_{B_q}^2-s(u,q^2)}{M^2}\right],
\label{eq:I1_definition}
\end{align}

Using the Borel exponent and continuum-subtraction prescription of
Ref.~\cite{SunWangHuang2012}, we define the spectral variable as
\begin{equation}
s(u,q^2)=
\frac{m_b^2-(1-u)q^2+u(1-u)m_A^2}{u}.
\label{eq:s_function}
\end{equation}
The lower integration limit \(\Delta\) is determined by the condition
\(s(\Delta,q^2)=s_0\) for continuum subtraction:
\begin{equation}
\Delta=
\frac{
\sqrt{\bigl(s_0-m_A^2-q^2\bigr)^2
      +4m_A^2\bigl(m_b^2-q^2\bigr)}
-\bigl(s_0-m_A^2-q^2\bigr)
}
{2m_A^2}.
\label{eq:Delta_definition}
\end{equation}

In the chiral-current approach at leading order and leading twist,
the form factors satisfy the following relations~\cite{SunWangHuang2012}:
\begin{equation}
A(q^2)=A_2(q^2)=A_+(q^2),
\qquad
A_-(q^2)=-A_+(q^2).
\label{eq:chiral_relations}
\end{equation}
Substituting these relations into Eq.~\eqref{eq:A0_general_relation},
we obtain
\begin{equation}
A_0(q^2)=A_3(q^2)
+\frac{q^2}{2m_A(m_{B_q}-m_A)}A_2(q^2).
\label{eq:A0_reconstruction}
\end{equation}
At zero momentum transfer, this relation satisfies the kinematic constraint \(A_0(0)=A_3(0)\).

The sign of the \(q^2 I_0\) term in Eq.~\eqref{eq:LCSR_A0} is
determined by Eq.~\eqref{eq:A0_reconstruction} and differs from that
in Eq.~(26) of Ref.~\cite{SunWangHuang2012}. Our result follows directly
from Eqs.~\eqref{eq:A0_general_relation} and \eqref{eq:chiral_relations}.
Note that the kinematic constraint \(A_0(0)=A_3(0)\) is satisfied for
either sign and therefore cannot be used to determine this sign.

\subsection{Mixing of the axial-vector mesons}
\label{subsec:mixing}

The sum rules in Sec.~\ref{subsec:lcsr} are first evaluated for the
unmixed axial-vector basis states. To obtain the form factors for the
mixed \(f_1\), \(h_1\), and \(K_1\) mesons, we need to account for
state mixing. The $f_1$ and $h_1$ axial-vector mesons are mixtures of SU(3) singlet and octet states,
while the strange \(K_1\) mesons mix the \(^3P_1\) and \(^1P_1\)
basis states.

For the mixed $f_1$ and $h_1$ axial-vector mesons, we use the
SU(3) singlet--octet mixing convention of
Refs.~\cite{Yang2007,Yang2008,YangMixing2011,ChengMixing2012},
\begin{align}
|f_1(1285)\rangle
&=\cos\theta_{3P_1}|f_1\rangle
 +\sin\theta_{3P_1}|f_8\rangle,
\nonumber\\
|f_1(1420)\rangle
&=-\sin\theta_{3P_1}|f_1\rangle
 +\cos\theta_{3P_1}|f_8\rangle,
\label{eq:f1_mixing}
\\[1mm]
|h_1(1170)\rangle
&=\cos\theta_{1P_1}|h_1\rangle
 +\sin\theta_{1P_1}|h_8\rangle,
\nonumber\\
|h_1(1415)\rangle
&=-\sin\theta_{1P_1}|h_1\rangle
 +\cos\theta_{1P_1}|h_8\rangle,
\label{eq:h1_mixing}
\end{align}
The strange \(K_1\) mesons are mixtures of the \(K_{1A}\) and \(K_{1B}\)
basis states~\cite{Yang2008,HatanakaYang2008,ChengMixing2012},
\begin{align}
|K_1(1270)\rangle
&=\sin\theta_K|K_{1A}\rangle
 +\cos\theta_K|K_{1B}\rangle,
\nonumber\\
|K_1(1400)\rangle
&=\cos\theta_K|K_{1A}\rangle
 -\sin\theta_K|K_{1B}\rangle.
\label{eq:K1_mixing}
\end{align}
The numerical mixing angles are specified in Sec.~\ref{sec:inputs}.
Angles quoted in a different flavor basis or with different phases
for the basis states must be converted to the conventions in
Eqs.~\eqref{eq:f1_mixing}--\eqref{eq:K1_mixing} before comparison
\cite{ChengMixing2012,LHCb2014F1Mixing,BESIII2018H1}.

The form-factor definitions in Eqs.~\eqref{eq:ff_axial_current}
and \eqref{eq:ff_vector_current} contain mass factors that differ
between the basis states and the mixed states. We therefore apply
the mixing relations to the hadronic matrix elements, including these
mass factors. Consider a mixed state
\begin{equation}
|F\rangle=c_X|X\rangle+c_Y|Y\rangle,
\label{eq:generic_state_mixing}
\end{equation}
with masses \(m_F\), \(m_X\), and \(m_Y\). Here,
\(A^{X,Y}(q^2)\) and \(A_i^{X,Y}(q^2)\) (\(i=0,1,2,3\)) denote the form
factors for the \(B_q\to X,Y\) transitions to unmixed basis states,
while \(A^F(q^2)\) and \(A_i^F(q^2)\) are those for the mixed-state
\(B_q\to F\) transition. We substitute the mixing relation into
the matrix elements and compare the coefficients of the independent
Lorentz structures in Eqs.~\eqref{eq:ff_axial_current} and
\eqref{eq:ff_vector_current}. For example, the coefficient of
\(\epsilon_\mu^*\) determines \(A_1^F\), including its mass factor.
In this way, we obtain
\begin{align}
A^{F}(q^2)
={}&(m_{B_q}-m_F)
\left[
\frac{c_X A^{X}(q^2)}{m_{B_q}-m_X}
+\frac{c_Y A^{Y}(q^2)}{m_{B_q}-m_Y}
\right],
\label{eq:mix_A}
\\
A_1^{F}(q^2)
={}&\frac{1}{m_{B_q}-m_F}
\left[
c_X(m_{B_q}-m_X)A_1^{X}(q^2)
+c_Y(m_{B_q}-m_Y)A_1^{Y}(q^2)
\right],
\label{eq:mix_A1}
\\
A_2^{F}(q^2)
={}&(m_{B_q}-m_F)
\left[
\frac{c_X A_2^{X}(q^2)}{m_{B_q}-m_X}
+\frac{c_Y A_2^{Y}(q^2)}{m_{B_q}-m_Y}
\right].
\label{eq:mix_A2}
\end{align}
The form factor \(A_3^F\) is then obtained from the kinematic relation
\begin{equation}
A_3^F(q^2)=
\frac{m_{B_q}-m_F}{2m_F}A_1^F(q^2)
-\frac{m_{B_q}+m_F}{2m_F}A_2^F(q^2).
\label{eq:mix_A3}
\end{equation}
For \(A_0^F\), we obtain the following relation by comparing the
coefficients of the \((\epsilon^*\!\cdot q)q_\mu\) term:
\begin{align}
A_0^F(q^2)
={}&A_3^F(q^2)
+c_X\frac{m_X}{m_F}
\bigl[A_0^X(q^2)-A_3^X(q^2)\bigr]
\nonumber\\
&+c_Y\frac{m_Y}{m_F}
\bigl[A_0^Y(q^2)-A_3^Y(q^2)\bigr].
\label{eq:mix_A0}
\end{align}
These relations include the mass factors in the matrix elements and
ensure that the kinematic constraint \(A_0^F(0)=A_3^F(0)\) is satisfied,
provided that it holds for the basis states.

For the mixed states in Eqs.~\eqref{eq:f1_mixing}--\eqref{eq:K1_mixing},
the coefficients \((c_X,c_Y)\) are given by
\begin{align}
 f_1(1285):&\quad
 (c_{f_1},c_{f_8})=(\cos\theta_{3P_1},\sin\theta_{3P_1}),
\nonumber\\
 f_1(1420):&\quad
 (c_{f_1},c_{f_8})=(-\sin\theta_{3P_1},\cos\theta_{3P_1}),
\nonumber\\
 h_1(1170):&\quad
 (c_{h_1},c_{h_8})=(\cos\theta_{1P_1},\sin\theta_{1P_1}),
\nonumber\\
 h_1(1415):&\quad
 (c_{h_1},c_{h_8})=(-\sin\theta_{1P_1},\cos\theta_{1P_1}),
\nonumber\\
 K_1(1270):&\quad
 (c_{K_{1A}},c_{K_{1B}})=(\sin\theta_K,\cos\theta_K),
\nonumber\\
 K_1(1400):&\quad
 (c_{K_{1A}},c_{K_{1B}})=(\cos\theta_K,-\sin\theta_K).
\label{eq:mixing_coefficients}
\end{align}



\section{Numerical analysis and form-factor results}
\label{sec:ff}

The transition form factors encode the nonperturbative hadronic effects in \(B_{(s)}\) decays and are essential for calculating the corresponding decay observables. Using the light-cone sum rules derived in Sec.~\ref{sec:theory}, we calculate the \(B_{(s)}\to A\) transition form factors and estimate their theoretical uncertainties. The form factors for the axial-vector basis states are calculated first, and those for the mixed states are then obtained using the mixing relations in Sec.~\ref{subsec:mixing}.

At the quark level, the transitions considered in this work are induced by either \(b\to u\) or \(b\to s\) currents. The basis-state channels for \(b\to u\) are
\begin{equation*}
\begin{aligned}
\bar B^0&\to a_1^+(1260), &\bar B^0&\to b_1^+(1235),\\
B^-&\to f_1, &B^-&\to f_8,\\
B^-&\to h_1, &B^-&\to h_8,\\
\bar B_s^0&\to K_{1A}^+, &\bar B_s^0&\to K_{1B}^+.
\end{aligned}
\end{equation*}
and those for \(b\to s\) are
\begin{equation*}
\begin{aligned}
\bar B_d^0&\to\bar K_{1A}^0, &\bar B_d^0&\to\bar K_{1B}^0,\\
\bar B_s^0&\to f_1, &\bar B_s^0&\to f_8,\\
\bar B_s^0&\to h_1, &\bar B_s^0&\to h_8.
\end{aligned}
\end{equation*}

Here \(f_1,h_1\) are flavor singlet basis states and \(f_8,h_8\) are flavor octet basis states.

\subsection{Input parameters and numerical setup}
\label{sec:inputs}
The main inputs for the numerical analysis are the quark masses, meson masses and decay constants, and Gegenbauer moments of the axial-vector mesons. The masses and decay constants of the \(B_{(s)}\) mesons are taken from the PDG~\cite{PDG2026} and FLAG~\cite{FLAG2024,BazavovEtAl2018DecayConstants,BussoneEtAl2016,DowdallEtAl2013,HughesDaviesMonahan2018}, respectively:
\begin{equation*}
\begin{aligned}
m_{B^0}&=5.27972~\mathrm{GeV},\quad m_{B^+}=5.27941~\mathrm{GeV},\\
m_{B_s}&=5.36693~\mathrm{GeV},\\
f_B&=(0.1900\pm0.0013)~\mathrm{GeV},\quad f_{B_s}=(0.2303\pm0.0013)~\mathrm{GeV}.
\end{aligned}
\end{equation*}
For the \(b\)-quark mass, we take~\cite{SunWangHuang2012}
\begin{equation*}m_b=(4.8\pm0.1)~\mathrm{GeV}.\end{equation*}
The central values of the light-quark masses are obtained by approximately evolving the PDG values from \(\mu=2~\mathrm{GeV}\) to \(\mu=1~\mathrm{GeV}\) in the \(\overline{\mathrm{MS}}\) scheme~\cite{PDG2026,HerrenSteinhauser2018}. We use
\begin{equation*}
\begin{aligned}
m_u&=(2.85\pm0.12)~\mathrm{MeV},\quad m_d=(6.21\pm0.15)~\mathrm{MeV},\\
m_s&=(123\pm5)~\mathrm{MeV}.
\end{aligned}
\end{equation*}
The masses, transverse decay constants, and Gegenbauer moments of the axial-vector basis states are listed in Table~\ref{tab:axial_inputs}. We use the inputs of Refs.~\cite{Yang2007,Yang2008} with the flavor conventions specified below. For \(b_1(1235)\), we adopt the PDG central mass~\cite{PDG2026} and retain the mass uncertainty from Table~I of Ref.~\cite{Yang2008}.
\begin{center}
\begin{minipage}{\linewidth}
\captionof{table}{Input parameters for the axial-vector basis states. The LCDA parameters are quoted at \(\mu=1~\mathrm{GeV}\).}
\label{tab:axial_inputs}
\centering
\small\setlength{\tabcolsep}{5pt}
\begin{tabular}{@{}cccccc@{}}
\hline\hline
State
& \(m_A\) (GeV)
& \(f_A^\perp\) (GeV)
& \(a_0^\perp\)
& \(a_1^\perp\)
& \(a_2^\perp\) \\
\hline
\(a_1(1260)\)
& \(1.23\pm0.06\)
& \(0.238\pm0.010\)
& \(0\)
& \(-1.04\pm0.34\)
& \(0\)
\\

\(b_1(1235)\)
& \(1.2295\pm0.07\)
& \(0.180\pm0.008\)
& \(1\)
& \(0\)
& \(0.03\pm0.19\)
\\

\(f_1\)
& \(1.28\pm0.06\)
& \(0.245\pm0.013\)
& \(0\)
& \(-1.06\pm0.36\)
& \(0\)
\\

\(f_8\)
& \(1.29\pm0.05\)
& \(0.239\pm0.013\)
& \(0\)
& \(-1.11\pm0.31\)
& \(0\)
\\

\(h_1\)
& \(1.23\pm0.07\)
& \(0.180\pm0.012\)
& \(1\)
& \(0\)
& \(0.18\pm0.22\)
\\

\(h_8\)
& \(1.37\pm0.07\)
& \(0.190\pm0.010\)
& \(1\)
& \(0\)
& \(0.14\pm0.22\)
\\

\(K_{1A}\)
& \(1.31\pm0.06\)
& \(0.250\pm0.013\)
& \(-0.27^{+0.17}_{-0.03}\)
& \(-1.08\pm0.48\)
& \(-0.02\pm0.21\)
\\

\(K_{1B}\)
& \(1.34\pm0.08\)
& \(0.190\pm0.010\)
& \(1\)
& \(-0.30^{+0.33}_{-0.00}\)
& \(-0.02\pm0.22\)
\\
\hline\hline
\end{tabular}

\end{minipage}
\end{center}

For the \(K_{1A}\) and \(K_{1B}\) mesons, the signs of the \(G\)-parity-violating Gegenbauer moments depend on the quark-flavor convention used to define the LCDA~\cite{Yang2007,Yang2008}. The values in Table~\ref{tab:axial_inputs} correspond to the \(\bar B_s^0\to K_{1A},K_{1B}\) transitions, while for the \(\bar B_d^0\to\bar K_{1A}^0,\bar K_{1B}^0\) transitions, we use the following central values:
\begin{equation*}
\begin{aligned}
(a_0^\perp,a_1^\perp,a_2^\perp)_{K_{1A}}&=(0.27,-1.08,0.02),\\
(a_0^\perp,a_1^\perp,a_2^\perp)_{K_{1B}}&=(1,0.30,-0.02).
\end{aligned}
\end{equation*}
Following Ref.~\cite{SunWangHuang2012}, the continuum threshold for
the \(B\)-meson channels can be estimated from the mass and width of
the scalar \(B_0\) meson as
\begin{equation*}
s_0^{(B)} \sim
\left(M_{B_0}-\frac{\Gamma_{B_0}}{2}\right)^2
\simeq 32~\mathrm{GeV}^2,
\end{equation*}
where \(M_{B_0}\simeq 5.74~\mathrm{GeV}\) and
\(\Gamma_{B_0}\simeq 0.20~\mathrm{GeV}\).
We take \(s_0=33~\mathrm{GeV}^2\) for the \(B\) channels and \(s_0=32~\mathrm{GeV}^2\) for the \(B_s\) channels. The corresponding variation ranges are \(32\text{--}34~\mathrm{GeV}^2\) and \(31\text{--}33~\mathrm{GeV}^2\), respectively. The values of \(M^2\) and \(s_0\) for each transition are listed in Table~\ref{tab:sumrule_inputs}.
\begin{center}
\begin{minipage}{\linewidth}
\captionof{table}{Borel parameters and continuum thresholds (\(\mathrm{GeV}^2\)).}
\label{tab:sumrule_inputs}
\centering
\small
\setlength{\tabcolsep}{5pt}
\begin{tabular}{@{}ccc@{\hspace{1.8em}}ccc@{}}
\hline\hline
\multicolumn{3}{c}{\(b\to u\) transitions} &
\multicolumn{3}{c}{\(b\to s\) transitions} \\
\cline{1-3}\cline{4-6}
Transition & \(M^2\) & \(s_0\) & Transition & \(M^2\) & \(s_0\) \\
\hline
\(B\to a_1(1260)\)              & \(6.0\pm2.0\) & \(33.0\) & \(\bar B_d^0\to\bar K_{1A}^0\) & \(6.0\pm2.0\) & \(33.0\) \\
\(B\to b_1(1235)\)              & \(3.0\pm1.0\) & \(33.0\) & \(\bar B_d^0\to\bar K_{1B}^0\) & \(4.0\pm0.5\) & \(33.0\) \\
\(B^-\to f_1\)            & \(6.0\pm2.0\) & \(33.0\) & \(\bar B_s^0\to f_1\)    & \(5.5\pm0.5\) & \(32.0\) \\
\(B^-\to f_8\)            & \(6.0\pm2.0\) & \(33.0\) & \(\bar B_s^0\to f_8\)    & \(5.5\pm0.5\) & \(32.0\) \\
\(B^-\to h_1\)            & \(4.0\pm1.0\) & \(33.0\) & \(\bar B_s^0\to h_1\)    & \(4.0\pm0.5\) & \(32.0\) \\
\(B^-\to h_8\)            & \(4.0\pm0.8\) & \(33.0\) & \(\bar B_s^0\to h_8\)    & \(4.0\pm0.3\) & \(32.0\) \\
\(\bar B_s^0\to K_{1A}\) & \(4.5\pm0.8\) & \(32.0\) & & & \\
\(\bar B_s^0\to K_{1B}\) & \(2.0\pm0.5\) & \(32.0\) & & & \\
\hline\hline
\end{tabular}

\end{minipage}
\end{center}

For the mixed \(f_1\), \(h_1\), and \(K_1\) mesons, we adopt
the central mixing angles used by Di and Liu~\cite{DiLiu2025}, which are
close to the corresponding choices in
Refs.~\cite{Yang2008,HatanakaYang2008}:
\begin{equation*}
\theta_{3P_1}=23^\circ,\qquad\theta_{1P_1}=28^\circ,\qquad\theta_K=-34^\circ.
\end{equation*}
To study the sensitivity of our results to the mixing angles, we adopt the following intervals from Eq.~(4.4) of Ref.~\cite{Yang2008}:
\begin{equation*}
\begin{aligned}
0^\circ\leq\theta_{3P_1}\leq40.6^\circ,\qquad &10.9^\circ\leq\theta_{1P_1}\leq37.9^\circ,\\
-47^\circ\leq\theta_K\leq-21^\circ.&
\end{aligned}
\end{equation*}

\subsection{Borel-parameter and continuum-threshold dependence}
\label{sec:stability}
The Borel parameter \(M^2\) and the continuum threshold \(s_0\) are auxiliary parameters in the light-cone sum rules. To determine suitable working ranges for \(M^2\), we use the usual
sum-rule criteria of stability against variations in \(M^2\) and
suppression of higher-resonance and continuum contributions
\cite{ColangeloKhodjamirian2000,SunWangHuang2012}.

For numerical stability, in this work we impose the following
additional quantitative condition on the form factors:
\begin{equation}
\left|\left.\frac{\partial F(0,M^2)}{\partial M^2}\right|_{s_0}\right|\leq0.20~\mathrm{GeV}^{-2},\qquad F=A,A_1.
\label{eq:borel_slope}
\end{equation}
Following the continuum-suppression criterion of
Ref.~\cite{SunWangHuang2012}, we require that the magnitude of the
continuum contribution relative to the unsubtracted result does not
exceed 20\%:
\begin{equation}
R_{\mathrm{cont}}(F)=\left|\frac{\displaystyle\int_0^\Delta K_F(u,M^2)\,\mathrm{d}u}{\displaystyle\int_0^1 K_F(u,M^2)\,\mathrm{d}u}\right|\leq0.20,\qquad F=A,A_1,
\end{equation}
where \(K_F(u,M^2)\) is the integrand of the corresponding sum rule before continuum subtraction.

For the \(B\to a_1(1260)\) and \(B\to b_1(1235)\) transitions, we examine the dependence of the form factors on \(M^2\) at three values of the continuum threshold:
\begin{equation*}s_0=32,\ 33,\ 34~\mathrm{GeV}^2.\end{equation*}
Based on the above criteria, we adopt the following working ranges for the Borel parameter:
\begin{equation*}
\begin{aligned}
4~\mathrm{GeV}^2&\leq M^2\leq8~\mathrm{GeV}^2 &&(B\to a_1(1260)),\\
2.0~\mathrm{GeV}^2&\leq M^2\leq4.0~\mathrm{GeV}^2 &&(B\to b_1(1235)).
\end{aligned}
\end{equation*}
Similarly, for the \(\bar B_s^0\to K_{1A}\) and \(\bar B_s^0\to K_{1B}\) transitions, we obtain
\begin{equation*}
\begin{aligned}
3.7~\mathrm{GeV}^2&\leq M^2\leq5.3~\mathrm{GeV}^2 &&(\bar B_s^0\to K_{1A}),\\
1.5~\mathrm{GeV}^2&\leq M^2\leq2.5~\mathrm{GeV}^2 &&(\bar B_s^0\to K_{1B}).
\end{aligned}
\end{equation*}
The selected working ranges of \(M^2\) for all the transitions are listed in Table~\ref{tab:sumrule_inputs}.

\begin{figure*}[t]
\centering
\includegraphics[width=0.97\textwidth,keepaspectratio]{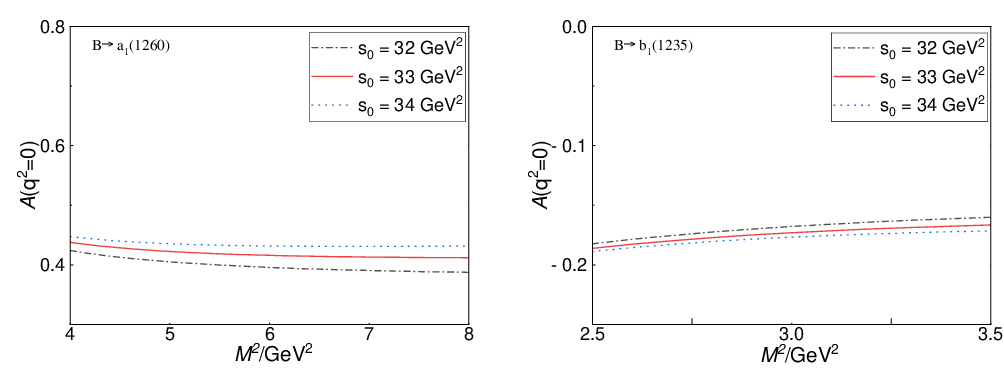}
\caption{Borel dependence of \(A(0)\) for \(B\to a_1(1260)\) (left) and \(B\to b_1(1235)\) (right).}
\label{fig:user_formfactor_stability_1}
\end{figure*}

\begin{figure*}[t]
\centering
\includegraphics[width=0.97\textwidth,keepaspectratio]{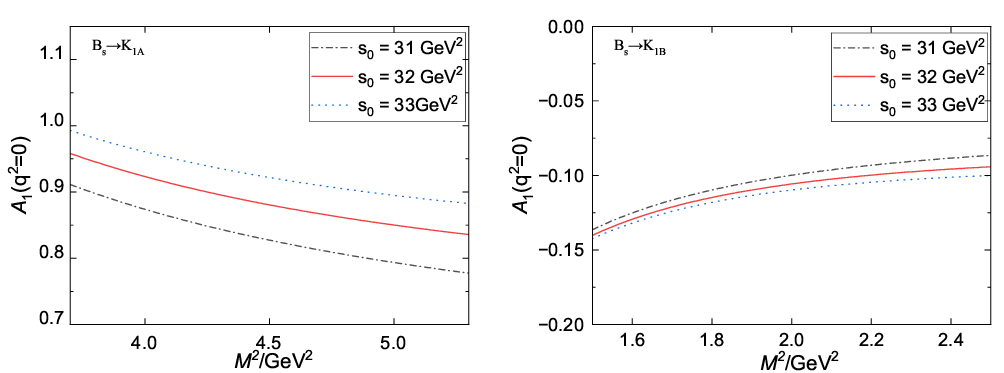}
\caption{Borel dependence of \(A_1(0)\) for \(\bar B_s^0\to K_{1A}\) (left) and \(\bar B_s^0\to K_{1B}\) (right).}
\label{fig:user_formfactor_stability_2}
\end{figure*}

Figure~\ref{fig:user_formfactor_stability_1} shows the dependence of \(A(0)\) on \(M^2\) for the \(B\to a_1(1260)\) and \(B\to b_1(1235)\) transitions at different values of \(s_0\). Figure~\ref{fig:user_formfactor_stability_2} shows the corresponding dependence of \(A_1(0)\) for the \(\bar B_s^0\to K_{1A}\) and \(\bar B_s^0\to K_{1B}\) transitions.

\FloatBarrier
\subsection[Form factors at q2=0 and theoretical uncertainties]{\texorpdfstring{Form factors at \(q^2=0\) and theoretical uncertainties}{Form factors at q squared equals zero and theoretical uncertainties}}
\label{sec:ff_zero}

Using the chiral-current LCSRs derived in Sec.~\ref{sec:theory}, we calculate the \(B_{(s)}\to A\) transition form factors at \(q^2=0\). The central values of the form factors for the 14 basis-state transitions are listed in Table~\ref{tab:basis_FF_zero}.

\begin{table*}[!t]
\centering
\caption{Form factors for \(B_{(s)}\to A\) transitions at \(q^2=0\).}
\label{tab:basis_FF_zero}
\small
\setlength{\tabcolsep}{7pt}
\begin{tabular}{@{}ccccc@{}}
\hline\hline
Transition & \(A_1(0)\) & \(A_2(0)\) & \(A_0(0)\) & \(A(0)\) \\
\hline
\(\bar B^0\to a_1^+(1260)\) & \(0.725\) & \(0.416\) & \(0.092\) & \(0.416\) \\
\(\bar B^0\to b_1^+(1235)\) & \(-0.294\) & \(-0.172\) & \(-0.029\) & \(-0.172\) \\
\(B^-\to f_1\) & \(0.444\) & \(0.248\) & \(0.059\) & \(0.248\) \\
\(B^-\to f_8\) & \(0.321\) & \(0.178\) & \(0.043\) & \(0.178\) \\
\(B^-\to h_1\) & \(-0.213\) & \(-0.124\) & \(-0.022\) & \(-0.124\) \\
\(B^-\to h_8\) & \(-0.154\) & \(-0.082\) & \(-0.019\) & \(-0.082\) \\
\(\bar B_d^0\to\bar K_{1A}^0\) & \(0.689\) & \(0.379\) & \(0.092\) & \(0.379\) \\
\(\bar B_d^0\to\bar K_{1B}^0\) & \(-0.450\) & \(-0.243\) & \(-0.059\) & \(-0.243\) \\
\(\bar B_s^0\to f_1\) & \(0.400\) & \(0.236\) & \(0.027\) & \(0.236\) \\
\(\bar B_s^0\to f_8\) & \(-0.579\) & \(-0.339\) & \(-0.040\) & \(-0.339\) \\
\(\bar B_s^0\to h_1\) & \(-0.207\) & \(-0.127\) & \(-0.009\) & \(-0.127\) \\
\(\bar B_s^0\to h_8\) & \(0.297\) & \(0.167\) & \(0.021\) & \(0.167\) \\
\(\bar B_s^0\to K_{1A}^+\) & \(0.881\) & \(0.513\) & \(0.057\) & \(0.513\) \\
\(\bar B_s^0\to K_{1B}^+\) & \(-0.106\) & \(-0.060\) & \(-0.009\) & \(-0.060\) \\
\hline\hline
\end{tabular}
\end{table*}

The form factors for the mixed axial-vector states and their theoretical uncertainties are presented in Table~\ref{tab:physical_FF_zero}.\label{sec:uncertainty_prescription} For the mixed states, we consider three sources of uncertainty.

The first uncertainty arises from the input parameters, including the \(b\)-quark mass, light-quark masses, \(B_{(s)}\)-meson decay constants, axial-vector basis-state masses, transverse decay constants, and Gegenbauer moments of the axial-vector mesons.

The second uncertainty arises from the variation of the mixing angles within the ranges given in Sec.~\ref{sec:inputs}.

The third uncertainty comes from the variation of the Borel parameters \(M^2\) within the working ranges listed in Table~\ref{tab:sumrule_inputs}.

For the unmixed \(a_1(1260)\) and \(b_1(1235)\) states, only the uncertainties from the input parameters and Borel parameters are considered.

\begin{table*}[!t]
\centering
\caption{Charged-current form factors at \(q^2=0\) for mixed states. The uncertainties refer, in order, to hadronic inputs, mixing angles (mixed states only), and Borel parameters.}
\label{tab:physical_FF_zero}
\fontsize{8}{9.6}\selectfont
\setlength{\tabcolsep}{0pt}
\renewcommand{\arraystretch}{1.5}
\begin{tabular*}{\textwidth}{@{\extracolsep{\fill}}lccc@{}}
\hline\hline
Channel & \(A_1(0)\) & \(A_2(0)=A(0)\) & \(A_0(0)\) \\
\hline
\(\bar B^0\to a_1^+(1260)\) & \(0.725^{+0.282}_{-0.276}{}^{+0.027}_{-0.002}\) & \(0.416^{+0.171}_{-0.163}{}^{+0.022}_{-0.004}\) & \(0.092^{+0.031}_{-0.037}{}^{+0.009}_{-0.015}\) \\
\(\bar B^0\to b_1^+(1235)\) & \(-0.294^{+0.160}_{-0.180}{}^{+0.012}_{-0.065}\) & \(-0.172^{+0.098}_{-0.113}{}^{+0.010}_{-0.044}\) & \(-0.029^{+0.010}_{-0.005}{}^{+0.009}_{-0.006}\) \\
\(B^-\to f_1(1285)\) & \(0.534^{+0.182}_{-0.177}{}^{+0.014}_{-0.090}{}^{+0.015}_{-0.001}\) & \(0.298^{+0.109}_{-0.102}{}^{+0.008}_{-0.050}{}^{+0.012}_{-0.002}\) & \(0.071^{+0.020}_{-0.023}{}^{+0.002}_{-0.012}{}^{+0.005}_{-0.008}\) \\
\(B^-\to f_1(1420)\) & \(0.126^{+0.110}_{-0.110}{}^{+0.207}_{-0.173}{}^{+0.011}_{-0.007}\) & \(0.065^{+0.058}_{-0.057}{}^{+0.107}_{-0.090}{}^{+0.008}_{-0.005}\) & \(0.017^{+0.014}_{-0.014}{}^{+0.027}_{-0.023}{}^{+0.004}_{-0.005}\) \\
\(B^-\to h_1(1170)\) & \(-0.254^{+0.094}_{-0.104}{}^{+0.020}_{-0.002}{}^{+0.004}_{-0.014}\) & \(-0.152^{+0.060}_{-0.068}{}^{+0.012}_{-0.001}{}^{+0.004}_{-0.010}\) & \(-0.028^{+0.009}_{-0.004}{}^{+0.003}_{-0.001}{}^{+0.004}_{-0.002}\) \\
\(B^-\to h_1(1415)\) & \(-0.032^{+0.064}_{-0.065}{}^{+0.047}_{-0.078}{}^{+0.008}_{-0.007}\) & \(-0.016^{+0.035}_{-0.035}{}^{+0.025}_{-0.041}{}^{+0.005}_{-0.005}\) & \(-0.006^{+0.005}_{-0.005}{}^{+0.005}_{-0.009}{}^{+0.001}_{-0.002}\) \\
\(\bar B_s^0\to K_1^+(1270)\) & \(-0.572^{+0.363}_{-0.473}{}^{+0.164}_{-0.134}{}^{+0.026}_{-0.051}\) & \(-0.341^{+0.226}_{-0.297}{}^{+0.098}_{-0.080}{}^{+0.017}_{-0.033}\) & \(-0.036^{+0.027}_{-0.016}{}^{+0.010}_{-0.008}{}^{+0.004}_{-0.002}\) \\
\(\bar B_s^0\to K_1^+(1400)\) & \(0.687^{+0.405}_{-0.446}{}^{+0.116}_{-0.151}{}^{+0.066}_{-0.043}\) & \(0.382^{+0.234}_{-0.256}{}^{+0.064}_{-0.084}{}^{+0.040}_{-0.026}\) & \(0.048^{+0.023}_{-0.032}{}^{+0.009}_{-0.011}{}^{+0.002}_{-0.003}\) \\
\hline\hline
\end{tabular*}

\end{table*}

\FloatBarrier

At the central values of the mixing angles, the form factors for \(B^-\to f_1(1420)\) and \(B^-\to h_1(1415)\) are suppressed relative to those for \(B^-\to f_1(1285)\) and \(B^-\to h_1(1170)\), respectively, due to destructive interference between the singlet and octet contributions.

We also calculate the form factors at \(q^2=0\) for the following \(b\to s\) transitions:
\[
\begin{aligned}
\bar B_s^0&\to f_1(1285),\ f_1(1420),\\
\bar B_s^0&\to h_1(1170),\ h_1(1415),\\
\bar B_d^0&\to\bar K_1^0(1270),\ \bar K_1^0(1400).
\end{aligned}
\]
The corresponding results are presented in Appendix~\ref{app:formfactor_results}.

From the numerical results in Table~\ref{tab:basis_FF_zero}, we find the following approximate relations at \(q^2=0\) for \(F=A_1,A_2,A\):
\begin{equation}
\begin{aligned}
\frac{F^{B f_1}(0)}{F^{B_s f_1}(0)}
&\simeq -\frac{2F^{B f_8}(0)}{F^{B_s f_8}(0)}\\
&\simeq \frac{F^{B h_1}(0)}{F^{B_s h_1}(0)}
\simeq -\frac{2F^{B h_8}(0)}{F^{B_s h_8}(0)}\simeq 1.
\end{aligned}
\label{eq:su3_f1_h1_relation}
\end{equation}
These results are consistent with the approximate \(SU(3)\) flavor symmetry relations discussed in Ref.~\cite{Yang2008}, while the corresponding ratios for \(A_0\) show larger deviations from unity.

For the \(B_{(s)}\to K_{1A,1B}\) transitions, the ratios in the order \((A_1,A_2,A_0)\) are
\begin{equation}
\begin{aligned}
\frac{F^{B K_{1A}}(0)}{F^{B_s K_{1A}}(0)} &\simeq (0.783,0.739,1.612),\\
\frac{F^{B K_{1B}}(0)}{F^{B_s K_{1B}}(0)} &\simeq (4.252,4.060,6.770).
\end{aligned}
\label{eq:su3_reduced_ratio}
\end{equation}
The deviations from unity are much larger for \(K_{1B}\) than for \(K_{1A}\). The cancellation between the contributions from different Gegenbauer moments suppresses the form factors for the \(\bar B_s^0\to K_{1B}\) transition and thus enhances the corresponding ratios.

Table~\ref{tab:literature_ff_sun} compares our form factors at \(q^2=0\) with those obtained using other theoretical approaches~\cite{SunWangHuang2012,Yang2008,LiLuWang2009,DiLiu2025}. We use Table~VIII of arXiv:0807.1171v4 for the results of Yang~\cite{Yang2008} and Table~1 of the published version of Ref.~\cite{SunWangHuang2012} for the chiral LCSR results.

\begin{table*}[!tp]
\centering
\caption{Absolute values of the form factors at \(q^2=0\). For \(K_1(1270)\) and \(K_1(1400)\), the pQCD and NLO LCSR results use \(\theta_K=-45^\circ\) and \(-34^\circ\), respectively.}
\label{tab:literature_ff_sun}
\small
\renewcommand{\arraystretch}{1.05}
\begin{tabular*}{\textwidth}{@{\extracolsep{\fill}}llcccc@{}}
\hline\hline
Transition & Method & \(|A_1(0)|\) & \(|A_2(0)|\) & \(|A_0(0)|\) & \(|A(0)|\) \\
\hline
\multirow{5}{*}{\(\bar B^0\to a_1^+(1260)\)} & This work & \(0.725\) & \(0.416\) & \(0.092\) & \(0.416\) \\
 & Chiral LCSR~\cite{SunWangHuang2012} & \(0.67\) & \(0.38\) & \(0.09\) & \(0.38\) \\
 & LCSR~\cite{Yang2008} & \(0.60\) & \(0.26\) & \(0.30\) & \(0.30\) \\
 & pQCD~\cite{LiLuWang2009} & \(0.43\) & \(0.13\) & \(0.34\) & \(0.26\) \\
 & NLO LCSR~\cite{DiLiu2025} & \(0.56\) & \(0.53\) & \(0.48\) & \(0.33\) \\
\addlinespace[4pt]
\multirow{5}{*}{\(\bar B^0\to b_1^+(1235)\)} & This work & \(0.294\) & \(0.172\) & \(0.029\) & \(0.172\) \\
 & Chiral LCSR~\cite{SunWangHuang2012} & \(0.26\) & \(0.15\) & \(0.04\) & \(0.15\) \\
 & LCSR~\cite{Yang2008} & \(0.32\) & \(0.06\) & \(0.39\) & \(0.16\) \\
 & pQCD~\cite{LiLuWang2009} & \(0.33\) & \(0.03\) & \(0.45\) & \(0.19\) \\
 & NLO LCSR~\cite{DiLiu2025} & \(0.74\) & \(0.70\) & \(0.64\) & \(0.44\) \\
\addlinespace[4pt]
\multirow{4}{*}{\(\bar B_s^0\to K_{1A}^+\)} & This work & \(0.881\) & \(0.513\) & \(0.057\) & \(0.513\) \\
 & LCSR~\cite{Yang2008} & \(0.49\) & \(0.22\) & \(0.19\) & \(0.24\) \\
 & pQCD~\cite{LiLuWang2009} & \(0.43\) & \(0.11\) & \(0.36\) & \(0.25\) \\
 & NLO LCSR~\cite{DiLiu2025} & \(0.64\) & -- & \(0.54\) & \(0.36\) \\
\addlinespace[4pt]
\multirow{4}{*}{\(\bar B_s^0\to K_{1B}^+\)} & This work & \(0.106\) & \(0.060\) & \(0.009\) & \(0.060\) \\
 & LCSR~\cite{Yang2008} & \(0.42\) & \(0.09\) & \(0.40\) & \(0.19\) \\
 & pQCD~\cite{LiLuWang2009} & \(0.33\) & \(0.03\) & \(0.42\) & \(0.18\) \\
 & NLO LCSR~\cite{DiLiu2025} & \(0.81\) & -- & \(0.69\) & \(0.47\) \\
\addlinespace[4pt]
\multirow{3}{*}{\(\bar B_s^0\to K_1^+(1270)\)} & This work & \(0.572\) & \(0.341\) & \(0.036\) & \(0.341\) \\
 & pQCD~\cite{LiLuWang2009} & \(0.07\) & \(0.06\) & \(0.04\) & \(0.05\) \\
 & NLO LCSR~\cite{DiLiu2025} & \(0.31\) & \(0.30\) & \(0.27\) & \(0.19\) \\
\addlinespace[4pt]
\multirow{3}{*}{\(\bar B_s^0\to K_1^+(1400)\)} & This work & \(0.687\) & \(0.382\) & \(0.048\) & \(0.382\) \\
 & pQCD~\cite{LiLuWang2009} & \(0.54\) & \(0.08\) & \(0.55\) & \(0.31\) \\
 & NLO LCSR~\cite{DiLiu2025} & \(0.98\) & \(0.94\) & \(0.79\) & \(0.56\) \\
\hline\hline
\end{tabular*}

\end{table*}

For the \(B\to a_1(1260)\) and \(B\to b_1(1235)\) transitions, our results are close to the previous chiral-current LCSR predictions~\cite{SunWangHuang2012}. Compared with other theoretical approaches, our values of \(A_0(0)\) are generally smaller. As follows from Eqs.~\eqref{eq:A3_definition} and \eqref{eq:A0A3_constraint}, \(A_0(0)\) is determined by the difference between two terms involving \(A_1(0)\) and \(A_2(0)\). The cancellation between these terms makes \(A_0(0)\) sensitive to the relative sizes of \(A_1(0)\) and \(A_2(0)\).

Another noticeable difference is that our form factors for the \(\bar B_s^0\to K_{1B}\) transition are generally smaller than those obtained using other approaches. This suppression arises from the cancellation between the contributions associated with the Gegenbauer moments \(a_0^\perp\) and \(a_1^\perp\) in the leading-twist LCDA.

The differences between these predictions may also arise from the choice of input parameters and the treatment of higher-twist contributions and radiative corrections.

\FloatBarrier

\subsection[q2 dependence and SSE parametrization for b to u transitions]{\texorpdfstring{\(q^2\) dependence and SSE parametrization for \(b\to u\) transitions}{q squared dependence and SSE parametrization for b to u transitions}}
\label{sec:sse}
\label{sec:formfactor}

The form factors obtained from the LCSRs are applicable in the following \(q^2\) region~\cite{SunWangHuang2012}:
\begin{equation}
0\leq q^2<(m_b-m_A)^2-2(m_b-m_A)\Lambda_{\mathrm{QCD}}.
\end{equation}
To extend the form factors to the entire physical kinematic region,
\begin{equation}
0\leq q^2\leq(m_{B_{(s)}}-m_A)^2,
\label{eq:q2_physical_range}
\end{equation}
we employ the simplified series expansion (SSE). The LCSR results in the range \(0\leq q^2\leq12~\mathrm{GeV}^2\) are used for the fits.

The four form factors \(F_i\in\{A,A_1,A_2,A_0\}\) are parametrized using the quadratic SSE~\cite{BourrelyCapriniLellouch2009,BharuchaStraubZwicky2016,ZengEtAl2025}:
\begin{equation}
F_i(q^2)=\frac{1}{P_i(q^2)}\Big[\alpha_0^{(i)}
+\alpha_1^{(i)}\Delta z(q^2)
+\alpha_2^{(i)}\big(\Delta z(q^2)\big)^2\Big],
\qquad \Delta z(q^2)=z(q^2)-z(0),
\label{eq:SSE}
\end{equation}
where the pole factor is
\begin{equation}
P_i(q^2)=1-\frac{q^2}{m_{R,i}^2},
\label{eq:SSE_pole}
\end{equation}
and the conformal variable is
\begin{equation}
z(t)=\frac{\sqrt{t_+-t}-\sqrt{t_+-t_0}}
{\sqrt{t_+-t}+\sqrt{t_+-t_0}},
\label{eq:z_variable}
\end{equation}
with
\begin{equation}
t_\pm=(m_{B_{(s)}}\pm m_A)^2,\qquad
t_0=t_+\left(1-\sqrt{1-\frac{t_-}{t_+}}\right).
\label{eq:t0_definition}
\end{equation}
The pole masses are chosen according to the quantum numbers of the
corresponding currents: \(1^-\) for \((A_1,A_2)\), \(0^+\) for
\(A_0\), and \(1^+\) for \(A\). We use a fixed set of pole-mass
inputs guided by the nonstrange bottom-meson spectrum~\cite{PDG2026}.
In particular, the scalar pole mass is adopted as a numerical input
guided by the estimate in Ref.~\cite{SunWangHuang2012},
rather than as a precisely measured resonance mass:
\begin{equation*}
\begin{aligned}
m_{R,A_1}=m_{R,A_2}&=5.325~\mathrm{GeV},\\
m_{R,A_0}&=5.740~\mathrm{GeV},\\
m_{R,A}&=5.726~\mathrm{GeV}.
\end{aligned}
\end{equation*}
The coefficient \(\alpha_0^{(i)}\) is fixed at \(F_i^{\mathrm{LCSR}}(0)\), while \(\alpha_1^{(i)}\) and \(\alpha_2^{(i)}\) are determined by fitting the LCSR results.

The relation \(A=A_2\) in Eq.~\eqref{eq:chiral_relations} holds for the leading-order, leading-twist sum rules. The independent SSE fits preserve \(A(0)=A_2(0)\) by construction, but the different pole factors allow the two functions to differ at nonzero \(q^2\). Likewise, we impose \(A_0(0)=A_3(0)\) at the origin without imposing Eq.~\eqref{eq:A0_reconstruction} on the extrapolated functions at every \(q^2\).

Following the fit-quality prescription of Ref.~\cite{ZengEtAl2025},
we define
\begin{equation}
\Delta_i=\frac{\displaystyle\sum_j
\big|F_i^{\mathrm{LCSR}}(q_j^2)-F_i^{\mathrm{SSE}}(q_j^2)\big|}
{\displaystyle\sum_j\big|F_i^{\mathrm{LCSR}}(q_j^2)\big|}
\times100\%,
\label{eq:SSE_delta}
\end{equation}
and require \(\Delta_i<1\%\) for the central fits. This criterion measures agreement with the LCSR results over the fit interval only. It does not bound the extrapolation error at larger \(q^2\).

The SSE parameters for the \(B\to a_1(1260)\) and \(B\to b_1(1235)\) transitions are listed in Table~\ref{tab:SSE}, while those for the remaining six charged-current basis-state transitions are given in Appendix~\ref{app:sse_coefficients}.
\begin{center}
\begin{minipage}{\linewidth}
\centering
\captionof{table}{SSE coefficients for \(B\to a_1(1260)\) and \(B\to b_1(1235)\).}
\label{tab:SSE}
\small
\setlength{\tabcolsep}{5pt}
\begin{tabular}{@{}cccccc@{}}
\hline\hline
Form factor & \(\alpha_0\) & \(m_R\) (GeV)
& \(\alpha_1\) & \(\alpha_2\) & \(\Delta(\%)\) \\
\hline
\multicolumn{6}{c}{\(\bar B^0\to a_1^+(1260)\)} \\
\(A_1\) & 0.725 & 5.325 & 2.917 & -8.108 & 0.031 \\
\(A_2\) & 0.416 & 5.325 & -1.038 & -6.576 & 0.147 \\
\(A_0\) & 0.092 & 5.740 & 0.055 & -5.270 & 0.458 \\
\(A\) & 0.416 & 5.726 & -1.365 & -3.985 & 0.132 \\
\hline
\multicolumn{6}{c}{\(\bar B^0\to b_1^+(1235)\)} \\
\(A_1\) & -0.294 & 5.325 & -0.391 & 1.323 & 0.018 \\
\(A_2\) & -0.172 & 5.325 & 0.800 & -4.209 & 0.118 \\
\(A_0\) & -0.029 & 5.740 & 0.085 & 0.643 & 0.266 \\
\(A\) & -0.172 & 5.726 & 0.902 & -6.726 & 0.209 \\
\hline\hline
\end{tabular}
\end{minipage}
\end{center}

All 32 fits with central input parameters satisfy the criterion \(\Delta_i<1\%\), with a maximum value of \(\Delta_{\max}=0.933\%\).

\begin{figure}[!bp]
\centering
\includegraphics[width=0.99\linewidth,keepaspectratio]{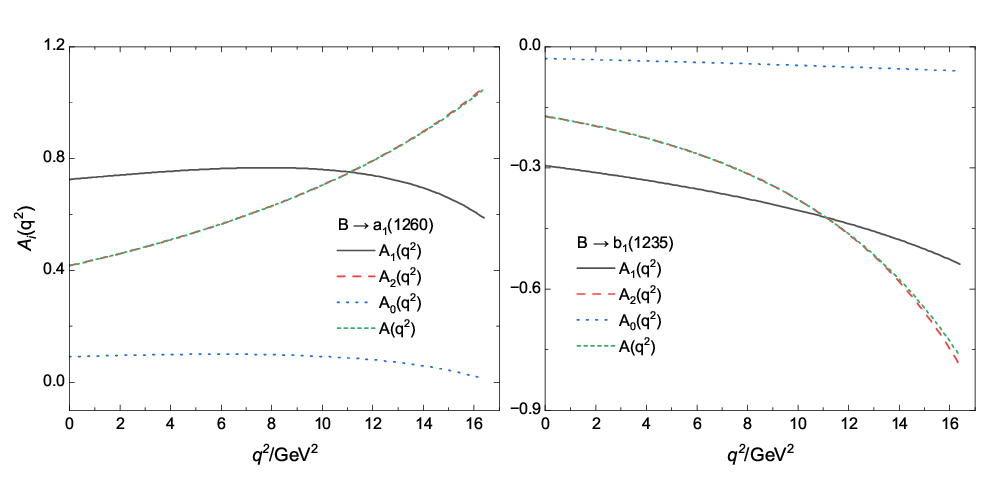}
\caption{Form factors versus \(q^2\) for \(B\to a_1(1260)\) (left) and \(B\to b_1(1235)\) (right).}
\label{fig:user_formfactor_q2_1}
\end{figure}

\begin{figure}[!bp]
\centering
\includegraphics[width=0.99\linewidth,keepaspectratio]{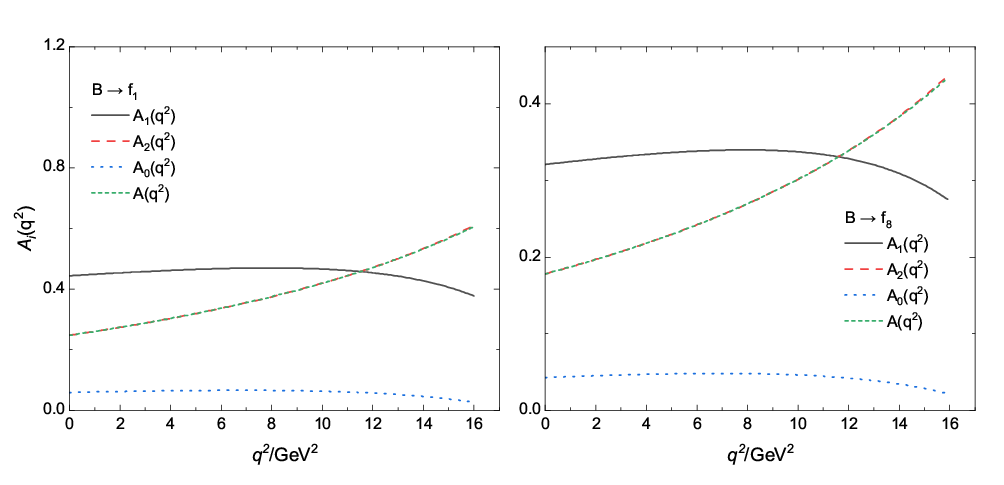}
\caption{Form factors versus \(q^2\) for \(B^-\to f_1\) (singlet, left) and \(B^-\to f_8\) (octet, right).}
\label{fig:user_formfactor_q2_2}
\end{figure}

\begin{figure}[!bp]
\centering
\includegraphics[width=0.99\linewidth,keepaspectratio]{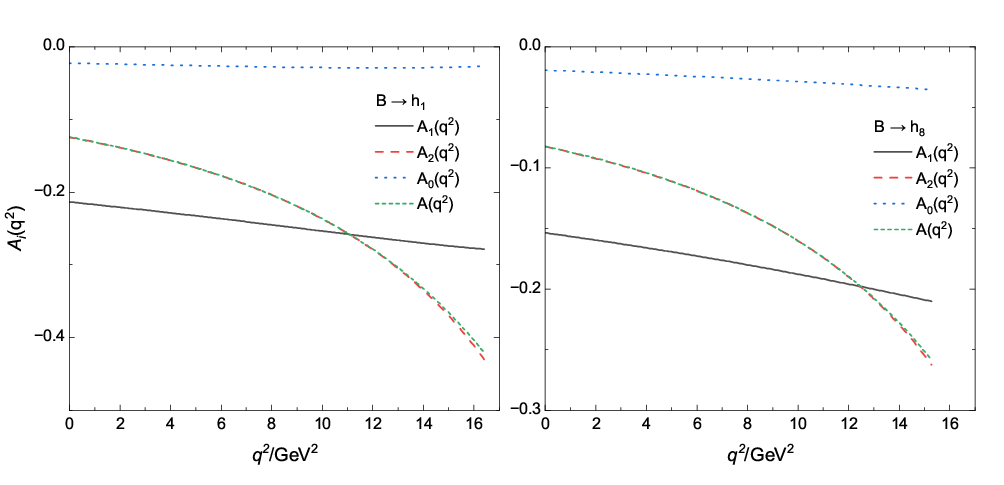}
\caption{Form factors versus \(q^2\) for \(B^-\to h_1\) (singlet, left) and \(B^-\to h_8\) (octet, right).}
\label{fig:user_formfactor_q2_3}
\end{figure}

\begin{figure}[!bp]
\centering
\includegraphics[width=0.99\linewidth,keepaspectratio]{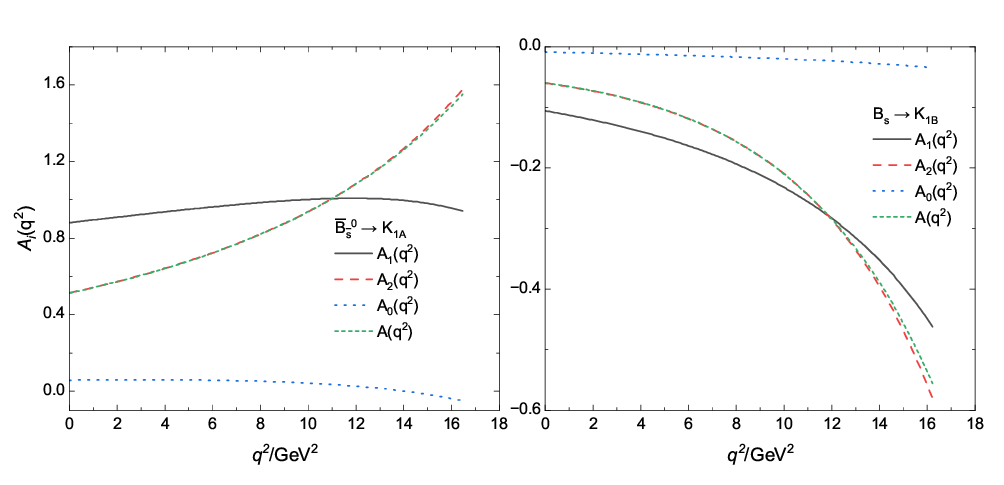}
\caption{Form factors versus \(q^2\) for \(\bar B_s^0\to K_{1A}\) (left) and \(\bar B_s^0\to K_{1B}\) (right).}
\label{fig:user_formfactor_q2_4}
\end{figure}

The \(q^2\) dependence of the form factors for the charged-current basis-state transitions is shown in Figs.~\ref{fig:user_formfactor_q2_1}--\ref{fig:user_formfactor_q2_4}. The form factors \(A(q^2)\) and \(A_2(q^2)\) exhibit nearly identical behavior, with their magnitudes generally increasing with \(q^2\). In contrast, \(A_1(q^2)\) generally shows a weaker dependence on \(q^2\), while the magnitude of \(A_0(q^2)\) remains relatively small. Although the form factors for the \(\bar B_s^0\to K_{1B}\) transition are small at \(q^2=0\), their magnitudes increase considerably with \(q^2\), particularly for \(A(q^2)\) and \(A_2(q^2)\).

\FloatBarrier

For each mixed pair, we divide the integrated light-lepton width to the heavier state by the corresponding width to the lighter state to obtain \(\mathcal R\). We vary the SSE order, the fit range, and the spacing of the \(q^2\) points to test the stability of these ratios.
\begin{center}
\begin{minipage}{\linewidth}
\centering
\captionof{table}{Sensitivity of the light-lepton width ratios to the SSE fit.}
\label{tab:sse_ratio_sensitivity}
\small
\setlength{\tabcolsep}{4pt}
\begin{tabular*}{\linewidth}{@{\extracolsep{\fill}}lccccc@{}}
\hline\hline
SSE order & Fit range (\(\mathrm{GeV}^2\)) & Step (\(\mathrm{GeV}^2\)) & \(\mathcal R_{f_1}\) & \(\mathcal R_{h_1}\) & \(\mathcal R_{K_1}\)\\
\hline
Quadratic & \([0,12]\) & \(0.25\) & 0.045 & 0.013 & 0.730 \\
Linear & \([0,12]\) & \(0.25\) & 0.044 & 0.013 & 0.738 \\
Quadratic & \([0,10]\) & \(0.25\) & 0.045 & 0.013 & 0.733 \\
Quadratic & \([0,12]\) & \(0.50\) & 0.045 & 0.013 & 0.730 \\
\hline\hline
\end{tabular*}

\end{minipage}
\end{center}

As shown in Table~\ref{tab:sse_ratio_sensitivity}, the largest absolute shift among the three ratios is \(0.008\), obtained for \(\mathcal R_{K_1}\) when the quadratic fit is replaced by a linear fit.
\FloatBarrier




\section{Semileptonic decay observables}
\label{sec:obs}

Using the form factors of Sec.~\ref{sec:ff}, we calculate the observables
for eight charged-current \(B_{(s)}\to A\ell^-\bar\nu_\ell\) decay channels
with \(\ell=e,\mu,\tau\). We first present the differential and integrated
decay widths, branching fractions, polarization fractions, forward--backward
asymmetries, and lepton-flavor ratios. We further investigate
axial-vector meson mixing and interference and analyze the sensitivity
of the decay width ratios to the input parameters.

\subsection{Helicity amplitudes and differential decay widths}
\label{sec:helicity_widths}

The effective Hamiltonian is the standard charged-current
operator~\cite{MohapatraEtAl2024,DiLiu2025},
\begin{equation}
\mathcal H_{\rm eff}=\frac{G_F}{\sqrt{2}}V_{ub}\,
\bar u\gamma^\mu(1-\gamma_5)b\,
\bar\ell\gamma_\mu(1-\gamma_5)\nu_\ell+\text{h.c.}
\label{eq:Heff_semileptonic}
\end{equation}
Here \(G_F=1.1663787\times10^{-5}~\mathrm{GeV}^{-2}\)~\cite{PDG2026},
and \(|V_{ub}|=3.89\times10^{-3}\)~\cite{PDG2026}.

Including the charged-lepton mass, the longitudinal and transverse
differential decay widths are given by
\cite{SunWangHuang2012,FaustovGalkin2013,IvanovKornerTran2016}:
\begin{align}
\frac{d\Gamma_L}{dq^2}&=N(q^2)\left[\left(1+\frac{m_\ell^2}{2q^2}\right)|H_0|^2
+\frac{3m_\ell^2}{2q^2}|H_t|^2\right],\label{eq:longitudinal_differential_width}\\
\frac{d\Gamma_\pm}{dq^2}&=N(q^2)\left(1+\frac{m_\ell^2}{2q^2}\right)|H_\pm|^2,
\end{align}
with
\begin{equation}
N(q^2)=\frac{G_F^2|V_{ub}|^2}{192\pi^3m_{B_q}^3}
q^2\sqrt{\lambda(q^2)}\left(1-\frac{m_\ell^2}{q^2}\right)^2
\end{equation}
and \(\lambda(q^2)=(m_{B_q}^2+m_A^2-q^2)^2-4m_{B_q}^2m_A^2\).
The corresponding helicity amplitudes
\cite{DiLiu2025,MohapatraEtAl2024}, expressed in the form-factor
conventions of Sec.~\ref{subsec:ffdef}, are
\begin{align}
H_\pm&=(m_{B_q}-m_A)A_1\mp\frac{\sqrt{\lambda}}{m_{B_q}-m_A}A,\\
H_0&=\frac{(m_{B_q}^2-m_A^2-q^2)(m_{B_q}-m_A)A_1
-\lambda A_2/(m_{B_q}-m_A)}{2m_A\sqrt{q^2}},\\
H_t&=\sqrt{\lambda/q^2}\,A_0.
\end{align}
The form factors are taken from Sec.~\ref{sec:ff}. The total differential
decay width is
\begin{align}
\frac{d\Gamma^{(\ell)}}{dq^2}
&=\frac{d\Gamma_L^{(\ell)}}{dq^2}
+\frac{d\Gamma_+^{(\ell)}}{dq^2}
+\frac{d\Gamma_-^{(\ell)}}{dq^2}\notag\\
&=\frac{G_F^2|V_{ub}|^2}{192\pi^3m_{B_q}^3}
q^2\sqrt{\lambda(q^2)}
\left(1-\frac{m_\ell^2}{q^2}\right)^2\notag\\
&\quad\times\left[\left(1+\frac{m_\ell^2}{2q^2}\right)
\left(|H_+|^2+|H_-|^2+|H_0|^2\right)
+\frac{3m_\ell^2}{2q^2}|H_t|^2\right].
\label{eq:total_differential_width}
\end{align}
For \(m_e=m_\mu=0\) this reduces to
\begin{equation}
\left.\frac{d\Gamma^{(\ell)}}{dq^2}\right|_{m_\ell=0}
=\frac{G_F^2|V_{ub}|^2}{192\pi^3m_{B_q}^3}
q^2\sqrt{\lambda(q^2)}
\left(|H_+|^2+|H_-|^2+|H_0|^2\right).
\label{eq:total_differential_width_massless}
\end{equation}
The longitudinal fraction is
\begin{equation}
F_L^{(\ell)}(q^2)=
\frac{d\Gamma_L^{(\ell)}/dq^2}
{d\Gamma^{(\ell)}/dq^2}.
\label{eq:FL_differential}
\end{equation}
For the \(\tau\) mode, we take
\(m_\tau=1.77693~\mathrm{GeV}\)~\cite{PDG2026}, in which case the
term proportional to \(m_\tau^2|H_t|^2\) in
Eqs.~\eqref{eq:longitudinal_differential_width} and
\eqref{eq:total_differential_width} contributes. The physical region is
\(m_\ell^2\le q^2\le q_{\rm max}^2=(m_{B_q}-m_A)^2\).

In the rest frame of the charged-lepton--antineutrino pair
\(\ell^-\bar\nu_\ell\), the angle \(\theta_\ell\) is defined between
the charged-lepton momentum and the direction opposite to the
axial-vector meson momentum. With \(x_\ell=\cos\theta_\ell\) and
\(r_\ell=m_\ell^2/q^2\), the angular distribution of the differential
decay width, summed over the axial-vector meson polarizations, is
given by~\cite{IvanovKornerTran2016,ColangeloDeFazioLoparco2019,MohapatraEtAl2024}
\begin{align}
\frac{d^2\Gamma^{(\ell)}}{dq^2\,dx_\ell}
&=\frac{3}{8}N(q^2)\biggl\{
 (1+x_\ell)^2|H_-|^2
 +(1-x_\ell)^2|H_+|^2
 +2(1-x_\ell^2)|H_0|^2\notag\\
&\quad +r_\ell\bigl[(1-x_\ell^2)
 (|H_+|^2+|H_-|^2)
 +2|H_t-x_\ell H_0|^2\bigr]\biggr\}.
\label{eq:lepton_angular_distribution}
\end{align}
Integrating with respect to \(x_\ell\) over the interval
\([-1,1]\) yields Eq.~\eqref{eq:total_differential_width}.
The forward--backward asymmetry is defined as
\begin{equation}
A_{\rm FB}^{\ell}(q^2)=
\frac{\displaystyle\left(\int_0^1-\int_{-1}^0\right)
 dx_\ell\,\frac{d^2\Gamma^{(\ell)}}{dq^2\,dx_\ell}}
 {\displaystyle\frac{d\Gamma^{(\ell)}}{dq^2}}.
\label{eq:afb_definition}
\end{equation}
Defining
\begin{align}
\mathcal H_P &= |H_-|^2-|H_+|^2,\notag\\
\mathcal H_{SL} &= \operatorname{Re}(H_0H_t^*),\notag\\
\mathcal H &=
 \left(1+\frac{r_\ell}{2}\right)
 (|H_+|^2+|H_-|^2+|H_0|^2)
 +\frac{3r_\ell}{2}|H_t|^2,
\label{eq:afb_helicity_combinations}
\end{align}
the forward--backward asymmetry can be written as
\begin{equation}
A_{\rm FB}^{\ell}(q^2)=\frac{3}{4}
 \frac{\mathcal H_P-2r_\ell\mathcal H_{SL}}
 {\mathcal H}.
\label{eq:afb_massive}
\end{equation}
For \(m_e=m_\mu=0\), the forward--backward asymmetry reduces
to~\cite{DiLiu2025}
\begin{equation}
A_{\rm FB}^{e/\mu}(q^2)=\frac{3}{4}
 \frac{|H_-|^2-|H_+|^2}
 {|H_+|^2+|H_-|^2+|H_0|^2}.
\label{eq:afb_massless}
\end{equation}
The opposite convention for \(\theta_\ell\) changes the sign of
\(A_{\rm FB}^{\ell}\).

The final-state meson masses \(m_A\) are~\cite{SunWangHuang2012,PDG2026}
\begin{equation*}
\begin{aligned}
(m_{a_1},m_{b_1},m_{f_1(1285)},m_{f_1(1420)})
  &=(1.23,1.2295,1.2818,1.4277)~\mathrm{GeV},\\
(m_{h_1(1170)},m_{h_1(1415)},m_{K_1(1270)},m_{K_1(1400)})
  &=(1.166,1.409,1.256,1.403)~\mathrm{GeV}.
\end{aligned}
\end{equation*}

\begin{figure}[!htbp]
\centering
\includegraphics[width=0.80\textwidth,keepaspectratio]{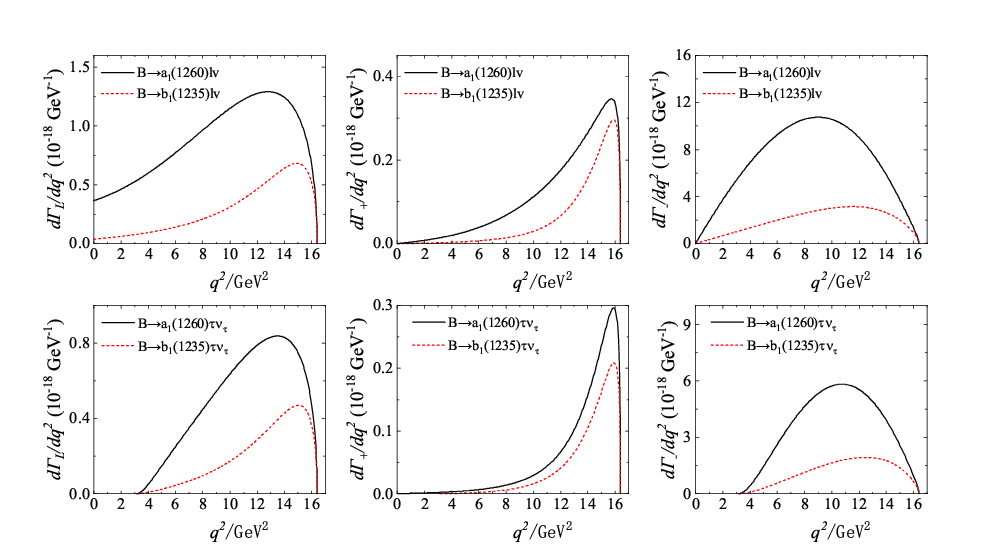}
\caption{Differential decay widths for each polarization in \(\bar B^0\to a_1^+(1260)\lqf\) (black solid) and \(\bar B^0\to b_1^+(1235)\lqf\) (red dashed). Upper: \(e/\mu\); lower: \(\tau\).}
\label{fig:user_differential_width_1}
\end{figure}

\begin{figure}[!htbp]
\centering
\includegraphics[width=0.80\textwidth,keepaspectratio]{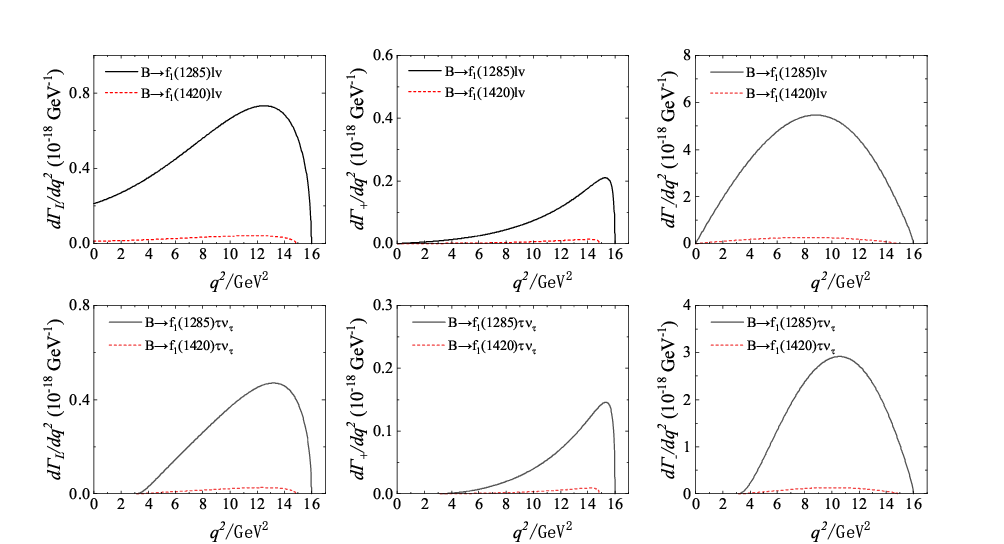}
\caption{Differential decay widths for each polarization in \(B^-\to f_1(1285)\lqf\) (black solid) and \(B^-\to f_1(1420)\lqf\) (red dashed). Upper: \(e/\mu\); lower: \(\tau\).}
\label{fig:user_differential_width_2}
\end{figure}

\begin{figure}[!htbp]
\centering
\includegraphics[width=0.80\textwidth,keepaspectratio]{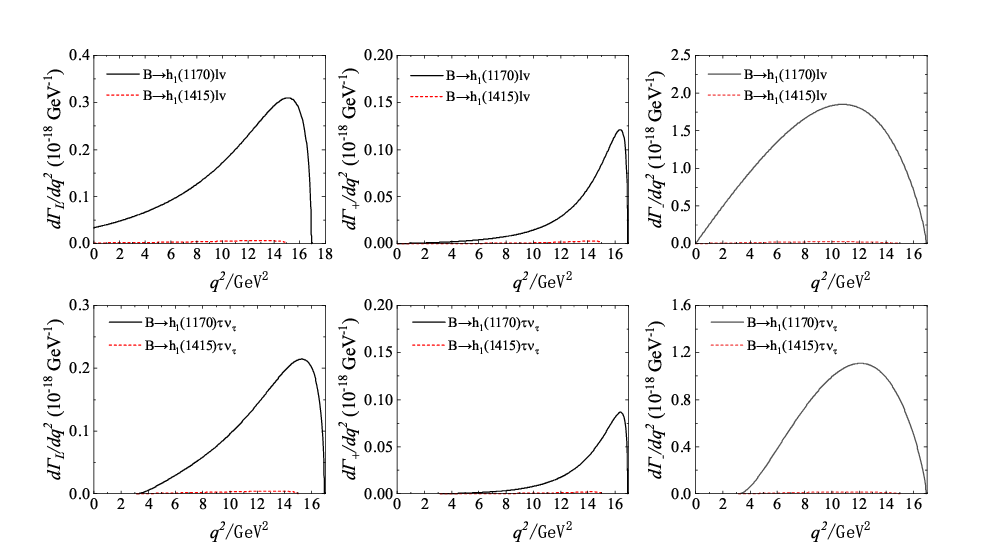}
\caption{Differential decay widths for each polarization in \(B^-\to h_1(1170)\lqf\) (black solid) and \(B^-\to h_1(1415)\lqf\) (red dashed). Upper: \(e/\mu\); lower: \(\tau\).}
\label{fig:user_differential_width_3}
\end{figure}

\begin{figure}[!htbp]
\centering
\includegraphics[width=0.80\textwidth,keepaspectratio]{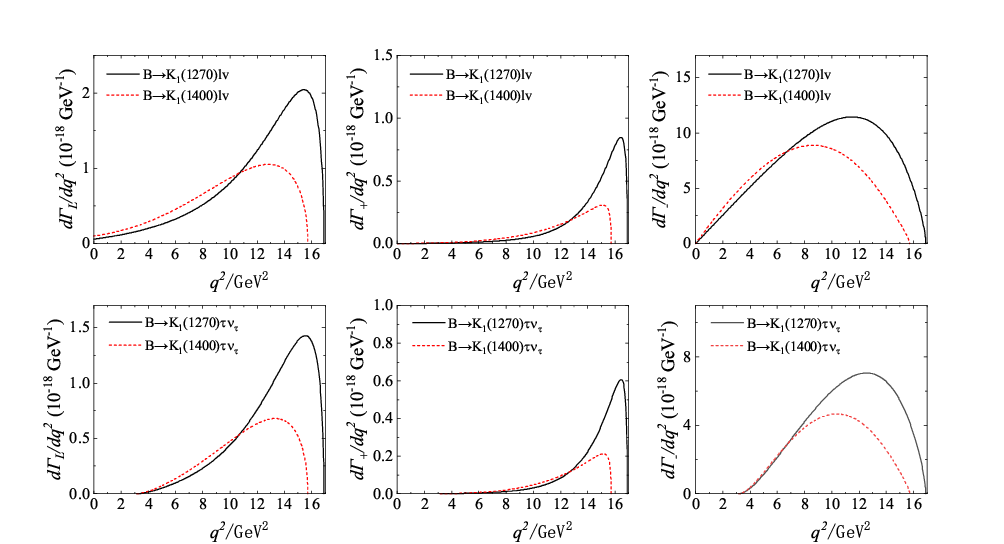}
\caption{Differential decay widths for each polarization in \(\bar B_s^0\to K_1^+(1270)\lqf\) (black solid) and \(\bar B_s^0\to K_1^+(1400)\lqf\) (red dashed). Upper: \(e/\mu\); lower: \(\tau\).}
\label{fig:user_differential_width_4}
\end{figure}

Figures~\ref{fig:user_differential_width_1}--\ref{fig:user_differential_width_4}
show the differential decay widths for the \(a_1\), \(b_1\), \(f_1\),
\(h_1\), and \(K_1\) channels over the physical \(q^2\) range.

Over most of the physical \(q^2\) range, the differential widths
for all eight channels satisfy
\[
\frac{d\Gamma_-^{(\ell)}}{dq^2}>
\frac{d\Gamma_L^{(\ell)}}{dq^2}>
\frac{d\Gamma_+^{(\ell)}}{dq^2}.
\]
For the \(f_1\) and \(h_1\) systems, the differential widths obey
\begin{align*}
\frac{d\Gamma_{B^-\to f_1(1420)\ell^-\bar\nu_\ell}}{dq^2}
&\ll
\frac{d\Gamma_{B^-\to f_1(1285)\ell^-\bar\nu_\ell}}{dq^2},\\
\frac{d\Gamma_{B^-\to h_1(1415)\ell^-\bar\nu_\ell}}{dq^2}
&\ll
\frac{d\Gamma_{B^-\to h_1(1170)\ell^-\bar\nu_\ell}}{dq^2}.
\end{align*}
The differential widths for
\(\bar B_s^0\to K_1^+(1270)\ell^-\bar\nu_\ell\) and
\(\bar B_s^0\to K_1^+(1400)\ell^-\bar\nu_\ell\) are comparable.

\FloatBarrier

\subsection{Integrated decay widths and branching fractions}
\label{sec:branching}
\label{sec:phenomenology_literature_comparison}

The integrated decay widths characterize the strengths of the
semileptonic transitions, while their helicity components provide
information on the polarization of the final-state axial-vector mesons.
The corresponding branching fractions can be compared directly with
experimental measurements and other theoretical predictions. The total
and transverse decay widths are given by~\cite{Yang2008}
\begin{equation}
\begin{aligned}
 \Gamma^{(\ell)}&=\Gamma_L^{(\ell)}+\Gamma_+^{(\ell)}+\Gamma_-^{(\ell)},\\
 \Gamma_T^{(\ell)}&=\Gamma_+^{(\ell)}+\Gamma_-^{(\ell)},
\end{aligned}
 \label{eq:integrated_total_width}
\end{equation}
where
\begin{equation}
 \Gamma_i^{(\ell)}=\int_{m_\ell^2}^{q_{\rm max}^2}
 dq^2\,\frac{d\Gamma_i^{(\ell)}}{dq^2},\qquad i=L,+,-.
 \label{eq:integrated_helicity_widths}
\end{equation}
The corresponding branching fraction is~\cite{HazraEtAl2024}
\begin{equation}
\mathcal B(B_q\to A\ell^-\bar\nu_\ell)
=\frac{\tau_{B_q}}{\hbar}\,\Gamma^{(\ell)},
\label{eq:branching_fraction_definition}
\end{equation}
Here \(\Gamma^{(\ell)}\) is expressed in GeV. For the rates quoted in \(\mathrm{s}^{-1}\) in Appendix~\ref{app:integrated_widths}, the conversion by \(1/\hbar\) has already been applied. The reduced Planck
constant is
\(\hbar=6.582119569\times10^{-25}~\mathrm{GeV\,s}\)~\cite{CODATA2022}.
We use the HFLAV lifetime averages for the 2026 PDG update~\cite{HFLAV2026}, with \(\tau_{B_s}=1/\Gamma_s\). For the earlier averages and methodology, see Ref.~\cite{HFLAV2023}.
\begin{equation*}
\begin{aligned}
\tau_{B^0}&=(1.5113\pm0.0027)~\mathrm{ps},\\
\tau_{B^+}&=(1.637\pm0.004)~\mathrm{ps},\\
\tau_{B_s}&=(1.515\pm0.006)~\mathrm{ps},
\end{aligned}
\end{equation*}

Table~\ref{tab:branching_fractions} presents the branching fractions
for the eight semileptonic decay channels of \(B_{(s)}\) mesons to
axial-vector mesons. The first uncertainty, which accounts for the hadronic inputs,
also includes the uncertainty in the initial-meson lifetime. For the mixed states,
the second and third categories arise from variations of the mixing
angle and the Borel parameter \(M^2\), respectively.
The corresponding decay widths \(\Gamma_+\), \(\Gamma_-\), \(\Gamma_L\), and \(\Gamma\) are
listed in Tables~\ref{tab:integrated_widths} and~\ref{tab:total_width_uncertainties}
of Appendix~\ref{app:integrated_widths}.

\begin{table*}[t]
\centering
\caption{Branching fractions for \(B_{(s)}\to A\ell^-\bar\nu_\ell\), in units of \(10^{-4}\).}
\label{tab:branching_fractions}
\small
\renewcommand{\arraystretch}{1.28}
\setlength{\tabcolsep}{5pt}
\begin{tabular}{@{}lcc@{}}
\hline\hline
Channel & \(\ell=e,\mu\) & \(\ell=\tau\) \\
\hline
\(\bar B^0\to a_1^+(1260)\) & \(3.011^{+2.518}_{-1.871}{}^{+0.593}_{-0.176}\) & \(1.270^{+1.045}_{-0.780}{}^{+0.302}_{-0.097}\) \\[1.5pt]
\(\bar B^0\to b_1^+(1235)\) & \(0.873^{+1.038}_{-0.591}{}^{+0.537}_{-0.105}\) & \(0.426^{+0.492}_{-0.275}{}^{+0.272}_{-0.055}\) \\[1.5pt]
\(B^-\to f_1(1285)\) & \(1.649^{+1.151}_{-0.918}{}^{+0.086}_{-0.509}{}^{+0.244}_{-0.073}\) & \(0.682^{+0.465}_{-0.374}{}^{+0.035}_{-0.211}{}^{+0.122}_{-0.039}\) \\[1.5pt]
\(B^-\to f_1(1420)\) & \(0.074^{+0.166}_{-0.091}{}^{+0.441}_{-0.074}{}^{+0.034}_{-0.018}\) & \(0.029^{+0.064}_{-0.035}{}^{+0.171}_{-0.029}{}^{+0.016}_{-0.009}\) \\[1.5pt]
\(B^-\to h_1(1170)\) & \(0.585^{+0.449}_{-0.299}{}^{+0.010}_{-0.094}{}^{+0.099}_{-0.037}\) & \(0.276^{+0.206}_{-0.134}{}^{+0.005}_{-0.045}{}^{+0.050}_{-0.019}\) \\[1.5pt]
\(B^-\to h_1(1415)\) & \(0.0075^{+0.0250}_{-0.0102}{}^{+0.0693}_{-0.0075}{}^{+0.0046}_{-0.0040}\) & \(0.0033^{+0.0089}_{-0.0043}{}^{+0.0295}_{-0.0033}{}^{+0.0022}_{-0.0019}\) \\[1.5pt]
\(\bar B_s^0\to K_1^+(1270)\) & \(3.208^{+5.767}_{-2.834}{}^{+1.240}_{-1.294}{}^{+0.931}_{-0.394}\) & \(1.569^{+2.769}_{-1.339}{}^{+0.561}_{-0.603}{}^{+0.495}_{-0.204}\) \\[1.5pt]
\(\bar B_s^0\to K_1^+(1400)\) & \(2.343^{+3.090}_{-2.561}{}^{+1.095}_{-1.065}{}^{+0.666}_{-0.461}\) & \(0.956^{+1.255}_{-1.050}{}^{+0.480}_{-0.455}{}^{+0.298}_{-0.213}\) \\
\hline\hline
\end{tabular}
\end{table*}

At the central input values, most light-lepton branching fractions
are of order \(10^{-4}\). In contrast, the branching fractions for
\(B^-\to f_1(1420)\ell^-\bar\nu_\ell\) and
\(B^-\to h_1(1415)\ell^-\bar\nu_\ell\) are substantially smaller than
those for \(B^-\to f_1(1285)\ell^-\bar\nu_\ell\) and
\(B^-\to h_1(1170)\ell^-\bar\nu_\ell\), respectively, in agreement with
the pattern found in Ref.~\cite{ZuoEtAl2026}. The origin of this
suppression is further discussed in Sec.~\ref{sec:mixing_angle_branching}.
For all eight channels, the branching fractions for the \(\tau\) modes
are smaller than those for the corresponding light-lepton modes,
primarily because of phase-space suppression due to the larger
\(\tau\)-lepton mass.

Table~\ref{tab:lit_branching_e} compares the light-lepton branching
fractions with previous theoretical predictions.

\begin{table*}[t]
\centering
\caption{Light-lepton branching fractions (\(10^{-4}\)). Di and Liu report muon modes. The other literature columns show electron modes. We identify the older \(h_1(1380)\) label with \(h_1(1415)\) for comparison.}
\label{tab:lit_branching_e}
\scriptsize
\setlength{\tabcolsep}{3pt}
\renewcommand{\arraystretch}{1.16}
\begin{tabular}{@{}lcccccc@{}}
\hline\hline
Channel & This work & Yang~\cite{Yang2008} & Di--Liu~\cite{DiLiu2025} & Kang~\cite{KangEtAl2018} & Zeng~\cite{ZengEtAl2025} & Zuo~\cite{ZuoEtAl2026} \\
\hline
\(\bar B^0\to a_1^+(1260)\) & \(3.011\) & \(3.020\) & \(3.230\) & -- & -- & \(3.96\) \\
\(\bar B^0\to b_1^+(1235)\) & \(0.873\) & \(1.930\) & \(5.630\) & -- & \(2.179\) & \(4.33\) \\
\(B^-\to f_1(1285)\) & \(1.649\) & \(1.750\) & \(5.310\) & \([0.380,0.730]\) & -- & \(1.96\) \\
\(B^-\to f_1(1420)\) & \(0.074\) & \(0.060\) & \(0.880\) & \([0.017,0.134]\) & -- & \(0.0672\) \\
\(B^-\to h_1(1170)\) & \(0.585\) & \(1.330\) & \(10.490\) & \([0.670,1.080]\) & -- & \(2.70\) \\
\(B^-\to h_1(1415)\) & \(0.0075\) & \(0.040\) & \(0.730\) & \([0,0.016]\) & -- & \(0.0572\) \\
\(\bar B_s^0\to K_1^+(1270)\) & \(3.208\) & \(4.530\) & \(1.150\) & \(2.470\) & -- & \(10.7\) \\
\(\bar B_s^0\to K_1^+(1400)\) & \(2.343\) & \(3.860\) & \(9.090\) & \(0.210\) & -- & \(1.79\) \\
\hline\hline
\end{tabular}
\end{table*}

The branching fractions for
\(\bar B^0\to a_1^+(1260)\ell^-\bar\nu_\ell\),
\(B^-\to f_1(1285)\ell^-\bar\nu_\ell\), and
\(B^-\to f_1(1420)\ell^-\bar\nu_\ell\) are close to the predictions of
Yang~\cite{Yang2008}. In addition, the branching fractions for the
two \(f_1\) channels are close to those obtained by Zuo et
al.~\cite{ZuoEtAl2026}. In contrast, the predictions for the \(b_1\)
and \(h_1\) channels differ considerably among the calculations.

Table~\ref{tab:lit_helicity_yang} compares our light-lepton decay widths \(\Gamma_-\), \(\Gamma_L\), and \(\Gamma\) with those of Yang~\cite{Yang2008}. We obtain the totals in the Yang column by summing the three helicity components in Table~VII of that reference.

\begin{table*}[t]
\centering
\caption{Decay widths \(\Gamma_-\), \(\Gamma_L\), and \(\Gamma\) for \(B_{(s)}\to A\ell^-\bar\nu_\ell\) (\(\ell=e,\mu\)) from this work and Ref.~\cite{Yang2008}, in units of \(10^6\,\mathrm{s}^{-1}\).}
\label{tab:lit_helicity_yang}
\scriptsize
\setlength{\tabcolsep}{4pt}
\renewcommand{\arraystretch}{1.14}
\begin{tabular}{@{}lrrrrrr@{}}
\hline\hline
 & \multicolumn{2}{c}{\(\Gamma_-\)}
 & \multicolumn{2}{c}{\(\Gamma_L\)}
 & \multicolumn{2}{c}{\(\Gamma\)}\\
\cline{2-3}\cline{4-5}\cline{6-7}
Channel & \multicolumn{1}{c}{This work} & \multicolumn{1}{c}{Yang} & \multicolumn{1}{c}{This work} & \multicolumn{1}{c}{Yang} & \multicolumn{1}{c}{This work} & \multicolumn{1}{c}{Yang} \\
\hline
\(\bar B^0\to a_1^+(1260)\) & \(174.642\) & \(115.000\) & \(21.841\) & \(74.800\) & \(199.265\) & \(197.400\) \\
\(\bar B^0\to b_1^+(1235)\) & \(49.255\) & \(37.700\) & \(7.079\) & \(85.500\) & \(57.764\) & \(126.500\) \\
\(B^-\to f_1(1285)\) & \(86.922\) & \(62.100\) & \(12.138\) & \(40.400\) & \(100.725\) & \(106.700\) \\
\(B^-\to f_1(1420)\) & \(3.797\) & \(2.200\) & \(0.641\) & \(1.100\) & \(4.540\) & \(3.400\) \\
\(B^-\to h_1(1170)\) & \(31.165\) & \(24.700\) & \(3.934\) & \(54.700\) & \(35.762\) & \(81.300\) \\
\(B^-\to h_1(1415)\) & \(0.359\) & \(0.800\) & \(0.084\) & \(1.800\) & \(0.461\) & \(2.700\) \\
\(\bar B_s^0\to K_1^+(1270)\) & \(187.482\) & \(141.000\) & \(20.397\) & \(159.000\) & \(211.727\) & \(309.200\) \\
\(\bar B_s^0\to K_1^+(1400)\) & \(138.348\) & \(119.000\) & \(14.222\) & \(135.000\) & \(154.629\) & \(263.400\) \\
\hline\hline
\end{tabular}
\end{table*}

At the central input values, all eight channels satisfy
\[
\Gamma_-^{(\ell)}>\Gamma_L^{(\ell)}>\Gamma_+^{(\ell)},
\qquad \ell=e,\mu,\tau.
\]
For \(\bar B^0\to a_1^+(1260)\ell^-\bar\nu_\ell\) and
\(B^-\to f_1(1285)\ell^-\bar\nu_\ell\), although our \(\Gamma_-\)
is larger and \(\Gamma_L\) is smaller, the total decay width
\(\Gamma\) is close to that obtained by Yang~\cite{Yang2008}.
For \(\bar B^0\to b_1^+(1235)\ell^-\bar\nu_\ell\) and
\(B^-\to h_1(1170)\ell^-\bar\nu_\ell\), our \(\Gamma\) is approximately
half of Yang's result, mainly because \(\Gamma_L\) is considerably
smaller, while \(\Gamma_-\) is about \(31\%\) and \(26\%\) larger, respectively.

To investigate the decay strengths of the two mixed
states in each system and to eliminate the dependence on
\(|V_{ub}|\) and the initial-meson lifetime in ratios of branching fractions, we define the light-lepton
decay width ratios for the \(f_1\), \(h_1\), and \(K_1\) systems as
\begin{equation}
\mathcal R\equiv\frac{\Gamma_{\rm heavy}}{\Gamma_{\rm light}},
\label{eq:direct_partner_ratio_scan}
\end{equation}
where \(\Gamma_{\rm heavy}\) and \(\Gamma_{\rm light}\) denote the
total decay widths to the heavier and lighter mixed states in
each system, respectively. Specifically,
\begin{align*}
\mathcal R_{f_1}
&=\frac{\Gamma_{B^-\to f_1(1420)\ell^-\bar\nu_\ell}}
{\Gamma_{B^-\to f_1(1285)\ell^-\bar\nu_\ell}},\\[3pt]
\mathcal R_{h_1}
&=\frac{\Gamma_{B^-\to h_1(1415)\ell^-\bar\nu_\ell}}
{\Gamma_{B^-\to h_1(1170)\ell^-\bar\nu_\ell}},\\[3pt]
\mathcal R_{K_1}
&=\frac{\Gamma_{\bar B_s^0\to K_1^+(1400)\ell^-\bar\nu_\ell}}
{\Gamma_{\bar B_s^0\to K_1^+(1270)\ell^-\bar\nu_\ell}},
\end{align*}
with \(\ell=e,\mu\). Since the two decays in each ratio have the
same initial meson, \(\mathcal R\) is also the ratio of the corresponding
branching fractions. Table~\ref{tab:partner_ratio_literature} compares
our ratios with values calculated from the literature entries in Table~\ref{tab:lit_branching_e}. For Kang et al., the \(f_1\) and \(h_1\) intervals are outer bounds obtained by combining opposite endpoints of the quoted ranges, not scans at common mixing angles.

\begin{table*}[!htbp]
\centering
\caption{Width ratios for \(B_{(s)}\to A\lqf\), \(\ell=e,\mu\). The first and second states in each row correspond to the numerator and denominator, respectively.}
\label{tab:partner_ratio_literature}
\footnotesize
\setlength{\tabcolsep}{3pt}
\renewcommand{\arraystretch}{1.12}
\begin{tabular}{@{}lccccc@{}}
\hline\hline
Process & This work & Yang~\cite{Yang2008} & Di--Liu~\cite{DiLiu2025} & Kang~\cite{KangEtAl2018} & Zuo~\cite{ZuoEtAl2026}\\
\hline
\(\Bf{f_1(1420,1285)}\) & 0.045 & 0.034 & 0.166 & \([0.023,\,0.353]\) & 0.034 \\
\(\Bf{h_1(1415,1170)}\) & 0.013 & 0.030 & 0.070 & \([0,\,0.024]\) & 0.021 \\
\(\Ks{1400,1270}\) & 0.730 & 0.852 & 7.90 & 0.085 & 0.167 \\
\hline\hline
\end{tabular}
\end{table*}

For the \(f_1\) and \(h_1\) systems, although the ratios differ
among the theoretical calculations, the results at their respective
central inputs satisfy
\[
\mathcal R_{f_1}<1,\qquad \mathcal R_{h_1}<1.
\]
Thus, the calculations consistently predict suppression of the decays
to the heavier states in both mixed systems.

In contrast, the predictions for \(\mathcal R_{K_1}\) differ
considerably. Our result, \(\mathcal R_{K_1}=0.730\), is close to
those of Yang~\cite{Yang2008} and Faustov and Galkin~\cite{FaustovGalkin2013},
whereas Di and Liu~\cite{DiLiu2025} obtain
\(\mathcal R_{K_1}=7.90\), corresponding to an ordering of the two
decay widths opposite to ours. Notably, this difference occurs despite
the same mixing angle \(\theta_K=-34^\circ\) being adopted in both
calculations, indicating that the mixing angle is not the only factor
determining \(\mathcal R_{K_1}\).

From Table~\ref{tab:literature_ff_sun}, the ratio of the basis-state
form factors in our calculation is
\[
\left|\frac{A_1^{K_{1B}}(0)}{A_1^{K_{1A}}(0)}\right|\simeq 0.120,
\]
whereas the corresponding ratio in Ref.~\cite{DiLiu2025} is \(1.27\)
in their \(V_1\) convention. Since the transition matrix elements for the two mixed
\(K_1\) states involve different linear combinations of the
\(K_{1A}\) and \(K_{1B}\) basis-state matrix elements, this difference may affect their decay widths.
The effects of mixing, interference, and input parameters on these
ratios are further examined in
Secs.~\ref{sec:mixing_angle_branching} and~\ref{sec:joint_lcda_sensitivity}.

\FloatBarrier

\subsection{Polarization and lepton-flavor observables}
\label{sec:normalized_observables}

In addition to the decay rates, the longitudinal polarization fractions
and forward--backward asymmetries provide information on the helicity
structure of the decays, while ratios of decay widths for different
lepton flavors serve as observables for testing lepton flavor
universality (LFU). The integrated longitudinal polarization fraction
and the LFU ratio are defined as~\cite{DiLiu2025,ZuoEtAl2026}:
\begin{equation}
F_L^{(\ell)}=\frac{\Gamma_L^{(\ell)}}{\Gamma^{(\ell)}}
=\frac{\displaystyle\int_{m_\ell^2}^{q_{\rm max}^2}
 dq^2\,\frac{d\Gamma_L^{(\ell)}}{dq^2}}
{\displaystyle\int_{m_\ell^2}^{q_{\rm max}^2}
 dq^2\,\frac{d\Gamma^{(\ell)}}{dq^2}},
\label{eq:FL_integrated}
\end{equation}
\begin{equation}
R_A^{(0)}=\frac{\Gamma_\tau}{\Gamma_{e/\mu}}.
\label{eq:lepton_flavor_ratio}
\end{equation}
Here \(\Gamma_\tau\) is calculated with the finite \(\tau\)-lepton mass,
while \(\Gamma_{e/\mu}\) is evaluated with \(m_e=m_\mu=0\); we denote
the corresponding ratio by \(R_A^{(0)}\). When the physical muon mass is
retained, we instead define \(R_A=\Gamma_\tau/\Gamma_\mu\).

The integrated forward--backward asymmetry is defined as
\begin{equation}
\langle A_{\rm FB}\rangle_\ell=
\frac{1}{\Gamma^{(\ell)}}
\int_{m_\ell^2}^{q_{\rm max}^2}dq^2\,
 A_{\rm FB}^{\ell}(q^2)
 \frac{d\Gamma^{(\ell)}}{dq^2}.
\label{eq:afb_integrated}
\end{equation}
For \(m_e=m_\mu=0\), this expression reduces to
\begin{equation}
\langle A_{\rm FB}\rangle_{e/\mu}=
\frac{3}{4}\frac{\Gamma_--\Gamma_+}{\Gamma}.
\label{eq:afb_integrated_massless}
\end{equation}
Table~\ref{tab:revised_ratios_polarization} presents the lepton-flavor
ratios and integrated longitudinal polarization fractions for the eight
decay channels. The uncertainties in this section follow the prescription
in Sec.~\ref{sec:uncertainty_prescription} and are given in the order of
hadronic inputs, mixing angles (where applicable), and the Borel
parameter \(M^2\).

\begin{table}[!htbp]
\centering
\caption{Lepton-flavor ratios and integrated longitudinal polarization fractions.}
\label{tab:revised_ratios_polarization}
\footnotesize
\setlength{\tabcolsep}{2.5pt}
\renewcommand{\arraystretch}{1.30}
\begin{tabular}{@{}lccc@{}}
\hline\hline
Channel & \(R_A^{(0)}\) & \(F_L^{e/\mu}\) & \(F_L^\tau\) \\
\hline
\(\bar B^0\to a_1^+(1260)\) & \(0.422^{+0.010}_{-0.011}{}^{+0.014}_{-0.008}\) & \(0.110^{+0.036}_{-0.037}{}^{+0.006}_{-0.009}\) & \(0.122^{+0.034}_{-0.036}{}^{+0.004}_{-0.006}\) \\[1.5pt]
\(\bar B^0\to b_1^+(1235)\) & \(0.488^{+0.045}_{-0.029}{}^{+0.007}_{-0.004}\) & \(0.123^{+0.048}_{-0.034}{}^{+0.011}_{-0.016}\) & \(0.141^{+0.043}_{-0.033}{}^{+0.010}_{-0.014}\) \\[1.5pt]
\(B^-\to f_1(1285)\) & \(0.414^{+0.009}_{-0.011}{}^{+0.000}_{-0.000}{}^{+0.011}_{-0.006}\) & \(0.121^{+0.034}_{-0.036}{}^{+0.000}_{-0.000}{}^{+0.005}_{-0.008}\) & \(0.134^{+0.032}_{-0.034}{}^{+0.000}_{-0.000}{}^{+0.003}_{-0.005}\) \\[1.5pt]
\(B^-\to f_1(1420)\) & \(0.389^{+0.008}_{-0.009}{}^{+0.005}_{-0.076}{}^{+0.026}_{-0.026}\) & \(0.141^{+0.032}_{-0.034}{}^{+0.697}_{-0.112}{}^{+0.025}_{-0.021}\) & \(0.157^{+0.029}_{-0.031}{}^{+0.617}_{-0.113}{}^{+0.018}_{-0.015}\) \\[1.5pt]
\(B^-\to h_1(1170)\) & \(0.472^{+0.031}_{-0.024}{}^{+0.000}_{-0.001}{}^{+0.005}_{-0.003}\) & \(0.110^{+0.039}_{-0.034}{}^{+0.001}_{-0.002}{}^{+0.006}_{-0.008}\) & \(0.127^{+0.037}_{-0.033}{}^{+0.001}_{-0.002}{}^{+0.005}_{-0.007}\) \\[1.5pt]
\(B^-\to h_1(1415)\) & \(0.439^{+0.155}_{-0.087}{}^{+0.064}_{-0.143}{}^{+0.012}_{-0.024}\) & \(0.183^{+0.216}_{-0.092}{}^{+0.462}_{-0.169}{}^{+0.094}_{-0.042}\) & \(0.197^{+0.241}_{-0.085}{}^{+0.429}_{-0.164}{}^{+0.078}_{-0.035}\) \\[1.5pt]
\(\bar B_s^0\to K_1^+(1270)\) & \(0.489^{+0.041}_{-0.025}{}^{+0.015}_{-0.010}{}^{+0.012}_{-0.005}\) & \(0.096^{+0.049}_{-0.032}{}^{+0.008}_{-0.005}{}^{+0.003}_{-0.003}\) & \(0.115^{+0.045}_{-0.031}{}^{+0.008}_{-0.005}{}^{+0.003}_{-0.003}\) \\[1.5pt]
\(\bar B_s^0\to K_1^+(1400)\) & \(0.408^{+0.023}_{-0.035}{}^{+0.010}_{-0.016}{}^{+0.009}_{-0.013}\) & \(0.092^{+0.038}_{-0.036}{}^{+0.004}_{-0.006}{}^{+0.003}_{-0.003}\) & \(0.112^{+0.036}_{-0.036}{}^{+0.004}_{-0.007}{}^{+0.002}_{-0.003}\) \\
\hline\hline
\end{tabular}
\end{table}

The central values of the longitudinal polarization fractions are below
\(0.20\) in all eight channels for both lepton modes, indicating that
transverse polarization dominates. For each channel, \(F_L^\tau\) is
slightly larger than \(F_L^{e/\mu}\). The central values of \(R_A^{(0)}\)
range from \(0.389\) to \(0.489\), reflecting the suppression of the
\(\tau\) decay rates by the larger lepton mass.

Table~\ref{tab:integrated_afb} presents the integrated forward--backward
asymmetries for the light-lepton and \(\tau\) modes.

\begin{table}[!htbp]
\centering
\caption{Integrated forward--backward asymmetries for \(B_{(s)}\to A\ell^-\bar\nu_\ell\).}
\label{tab:integrated_afb}
\small
\setlength{\tabcolsep}{3pt}
\renewcommand{\arraystretch}{1.30}
\begin{tabular}{@{}lcc@{}}
\hline\hline
Channel & \(\langle A_{\rm FB}\rangle_{e/\mu}\) & \(\langle A_{\rm FB}\rangle_\tau\) \\
\hline
\(\bar B^0\to a_1^+(1260)\) & \(0.647^{+0.037}_{-0.037}{}^{+0.007}_{-0.004}\) & \(0.530^{+0.041}_{-0.041}{}^{+0.008}_{-0.005}\) \\[1.5pt]
\(\bar B^0\to b_1^+(1235)\) & \(0.621^{+0.039}_{-0.058}{}^{+0.016}_{-0.010}\) & \(0.509^{+0.040}_{-0.054}{}^{+0.018}_{-0.012}\) \\[1.5pt]
\(B^-\to f_1(1285)\) & \(0.635^{+0.037}_{-0.036}{}^{+0.000}_{-0.000}{}^{+0.006}_{-0.003}\) & \(0.515^{+0.041}_{-0.039}{}^{+0.000}_{-0.000}{}^{+0.007}_{-0.004}\) \\[1.5pt]
\(B^-\to f_1(1420)\) & \(0.611^{+0.036}_{-0.034}{}^{+0.115}_{-0.705}{}^{+0.016}_{-0.020}\) & \(0.481^{+0.039}_{-0.037}{}^{+0.130}_{-0.843}{}^{+0.019}_{-0.023}\) \\[1.5pt]
\(B^-\to h_1(1170)\) & \(0.640^{+0.036}_{-0.044}{}^{+0.002}_{-0.001}{}^{+0.007}_{-0.005}\) & \(0.527^{+0.039}_{-0.045}{}^{+0.002}_{-0.001}{}^{+0.008}_{-0.006}\) \\[1.5pt]
\(B^-\to h_1(1415)\) & \(0.557^{+0.110}_{-0.343}{}^{+0.180}_{-0.541}{}^{+0.042}_{-0.092}\) & \(0.431^{+0.106}_{-0.372}{}^{+0.187}_{-0.634}{}^{+0.045}_{-0.101}\) \\[1.5pt]
\(\bar B_s^0\to K_1^+(1270)\) & \(0.650^{+0.035}_{-0.057}{}^{+0.007}_{-0.011}{}^{+0.003}_{-0.004}\) & \(0.543^{+0.037}_{-0.054}{}^{+0.006}_{-0.009}{}^{+0.003}_{-0.003}\) \\[1.5pt]
\(\bar B_s^0\to K_1^+(1400)\) & \(0.661^{+0.038}_{-0.041}{}^{+0.008}_{-0.005}{}^{+0.003}_{-0.002}\) & \(0.540^{+0.041}_{-0.044}{}^{+0.007}_{-0.005}{}^{+0.003}_{-0.003}\) \\
\hline\hline
\end{tabular}
\end{table}

The central values of the integrated forward--backward asymmetries
are positive in all eight channels and are smaller for \(\tau\) leptons
than for light leptons. The large positive asymmetries for light leptons
are consistent with the dominance of \(\Gamma_-\) discussed in
Sec.~\ref{sec:branching}.

The mixing-angle uncertainties in Tables~\ref{tab:revised_ratios_polarization}
and~\ref{tab:integrated_afb} show that the observables for
\(B^-\to f_1(1420)\ell^-\bar\nu_\ell\) and
\(B^-\to h_1(1415)\ell^-\bar\nu_\ell\) are particularly sensitive to the
mixing angle. For example, varying the mixing angle alone gives
\(F_L^{e/\mu}\) between \(0.029\) and \(0.838\) for
\(B^-\to f_1(1420)\ell^-\bar\nu_\ell\). Thus, transverse polarization
need not dominate over the full mixing-angle range.

Table~\ref{tab:lit_RA_comparison} compares our predictions for \(R_A\) and \(F_L^\mu\) with those of Di and Liu~\cite{DiLiu2025} and Zuo et al.~\cite{ZuoEtAl2026}. For all eight channels, our central estimates of \(R_A\) exceed those of Di and Liu, while our predictions for \(F_L^\mu\) lie below those of both groups.

\begin{table*}[!htbp]
\centering
\caption{Comparison of central values for \(R_A\) and \(F_L^\mu\).}
\label{tab:lit_RA_comparison}
\small
\setlength{\tabcolsep}{3pt}
\renewcommand{\arraystretch}{1.15}
\begin{tabular}{@{}lcccccc@{}}
\hline\hline
& \multicolumn{3}{c}{\(R_A\)} & \multicolumn{3}{c}{\(F_L^\mu\)} \\
\cline{2-4}\cline{5-7}
Channel & This work & Di--Liu~\cite{DiLiu2025} & Zuo~\cite{ZuoEtAl2026} & This work & Di--Liu~\cite{DiLiu2025} & Zuo~\cite{ZuoEtAl2026} \\
\hline
\(\bar B^0\to a_1^+(1260)\) & 0.423 & 0.334 & 0.396 & 0.110 & 0.366 & 0.441 \\
\(\bar B^0\to b_1^+(1235)\) & 0.489 & 0.336 & 0.343 & 0.123 & 0.359 & 0.806 \\
\(B^-\to f_1(1285)\) & 0.415 & 0.333 & 0.390 & 0.121 & 0.343 & 0.439 \\
\(B^-\to f_1(1420)\) & 0.390 & 0.302 & 0.360 & 0.141 & 0.362 & 0.405 \\
\(B^-\to h_1(1170)\) & 0.473 & 0.364 & 0.342 & 0.110 & 0.315 & 0.823 \\
\(B^-\to h_1(1415)\) & 0.440 & 0.322 & 0.291 & 0.183 & 0.341 & 0.858 \\
\(\bar B_s^0\to K_1^+(1270)\) & 0.490 & 0.344 & 0.368 & 0.096 & 0.374 & 0.724 \\
\(\bar B_s^0\to K_1^+(1400)\) & 0.409 & 0.304 & 0.397 & 0.092 & 0.405 & 0.208 \\
\hline\hline
\end{tabular}
\end{table*}

Retaining the physical muon mass changes these ratios only slightly: the central values of \(R_A\) span \(0.390\)--\(0.490\). The larger \(\tau\) mass restricts phase space and changes the helicity weights, so lepton-flavor universality does not require \(R_A=1\). A test of universality requires comparing measured ratios with these mass-dependent predictions and their uncertainties.
To see how the polarization fractions affect the lepton-flavor ratios,
we define the ratios of the longitudinal and transverse decay widths as
\[
R_L=\frac{\Gamma_L^{(\tau)}}{\Gamma_L^{(\mu)}},\qquad
R_T=\frac{\Gamma_T^{(\tau)}}{\Gamma_T^{(\mu)}}.
\]
The lepton-flavor ratio is then a weighted average of \(R_L\) and
\(R_T\), with weights given by the polarization fractions of the muon
mode:
\[
R_A=F_L^\mu R_L+(1-F_L^\mu)R_T.
\]
For \(\bar B^0\to a_1^+(1260)\ell^-\bar\nu_\ell\), we obtain
\(R_L\simeq0.47\) and \(R_T\simeq0.42\), compared with approximately
\(0.14\) and \(0.45\) from Tables~VI and VII of Ref.~\cite{DiLiu2025}.
The transverse ratios are similar, whereas the longitudinal ratio in
Ref.~\cite{DiLiu2025} is much smaller. Its larger longitudinal
polarization fraction also gives more weight to this strongly suppressed
longitudinal contribution, leading to a smaller lepton-flavor ratio
for this channel.

\FloatBarrier

\begin{figure}[!htbp]
\centering
\includegraphics[width=0.72\textwidth,keepaspectratio]{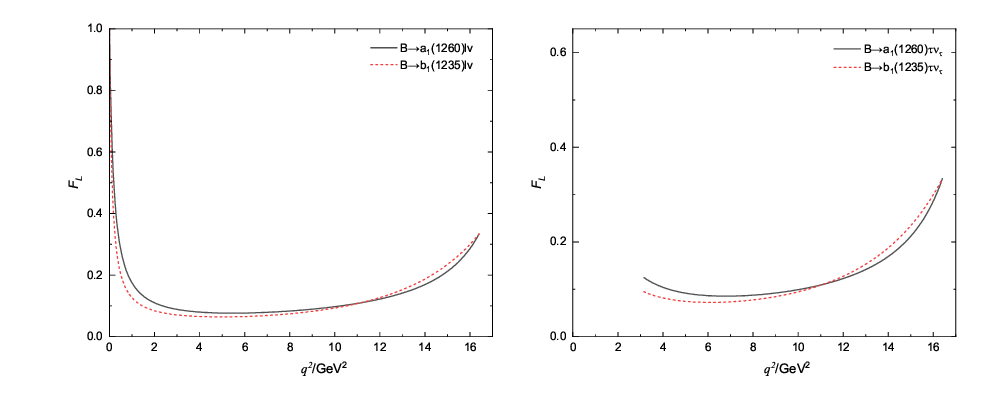}
\caption{Longitudinal polarization fraction \(F_L(q^2)\) for the decays
\(\bar B^0\to a_1^+(1260)\ell^-\bar\nu_\ell\) and
\(\bar B^0\to b_1^+(1235)\ell^-\bar\nu_\ell\). Left: \(e/\mu\); right: \(\tau\).}
\label{fig:user_angular_polarization_1}
\end{figure}

\begin{figure}[!htbp]
\centering
\includegraphics[width=0.72\textwidth,keepaspectratio]{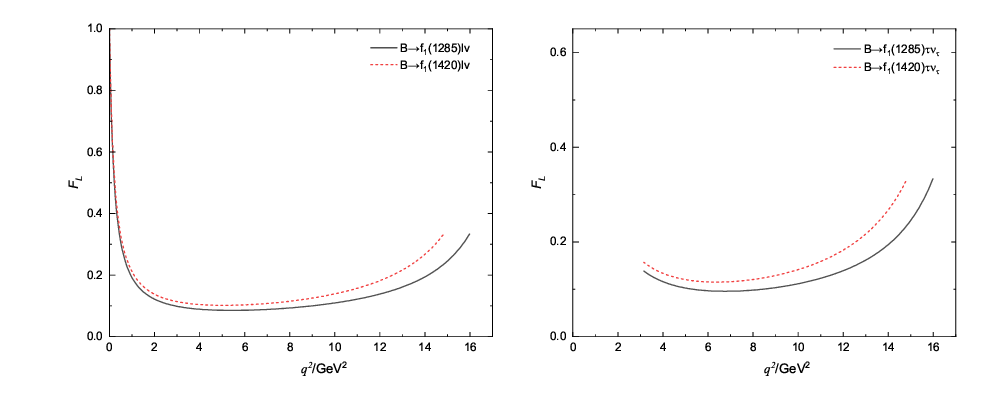}
\caption{Longitudinal polarization fraction \(F_L(q^2)\) for the decays
\(B^-\to f_1(1285)\ell^-\bar\nu_\ell\) and
\(B^-\to f_1(1420)\ell^-\bar\nu_\ell\). Left: \(e/\mu\); right: \(\tau\).}
\label{fig:user_angular_polarization_2}
\end{figure}

\begin{figure}[!htbp]
\centering
\includegraphics[width=0.72\textwidth,keepaspectratio]{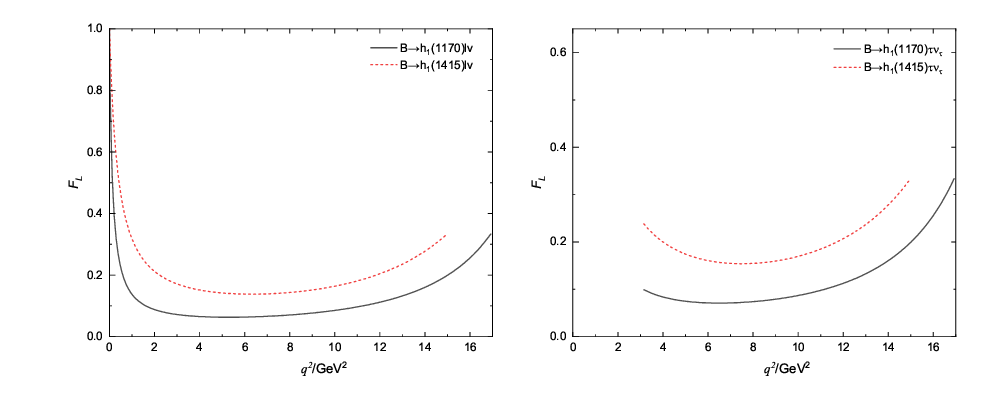}
\caption{Longitudinal polarization fraction \(F_L(q^2)\) for the decays
\(B^-\to h_1(1170)\ell^-\bar\nu_\ell\) and
\(B^-\to h_1(1415)\ell^-\bar\nu_\ell\). Left: \(e/\mu\); right: \(\tau\).}
\label{fig:user_angular_polarization_3}
\end{figure}

\begin{figure}[!htbp]
\centering
\includegraphics[width=0.72\textwidth,keepaspectratio]{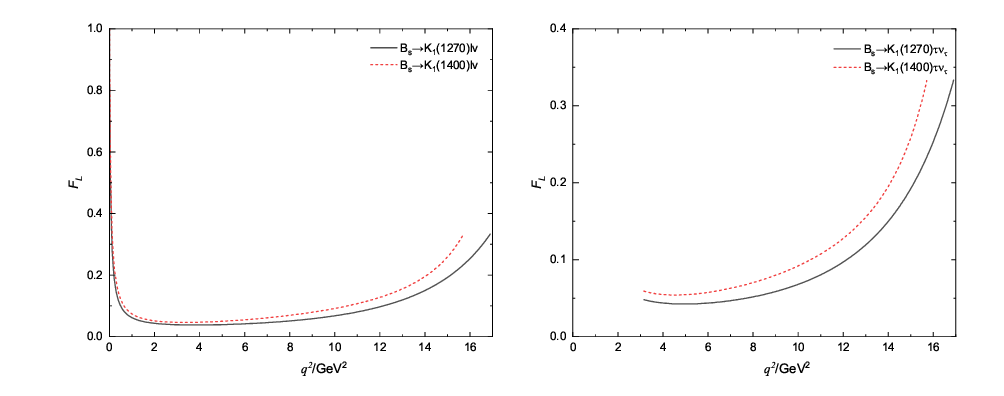}
\caption{Longitudinal polarization fraction \(F_L(q^2)\) for the decays
\(\bar B_s^0\to K_1^+(1270)\ell^-\bar\nu_\ell\) and
\(\bar B_s^0\to K_1^+(1400)\ell^-\bar\nu_\ell\). Left: \(e/\mu\); right: \(\tau\).}
\label{fig:user_angular_polarization_4}
\end{figure}

Figures~\ref{fig:user_angular_polarization_1}--\ref{fig:user_angular_polarization_4}
show the \(q^2\) dependence of the longitudinal polarization fraction
for the light-lepton and \(\tau\) modes. Transverse polarization dominates
over most of the physical region, consistent with the integrated results
in Table~\ref{tab:revised_ratios_polarization}.

\begin{figure}[!htbp]
\centering
\includegraphics[width=0.72\textwidth,keepaspectratio]{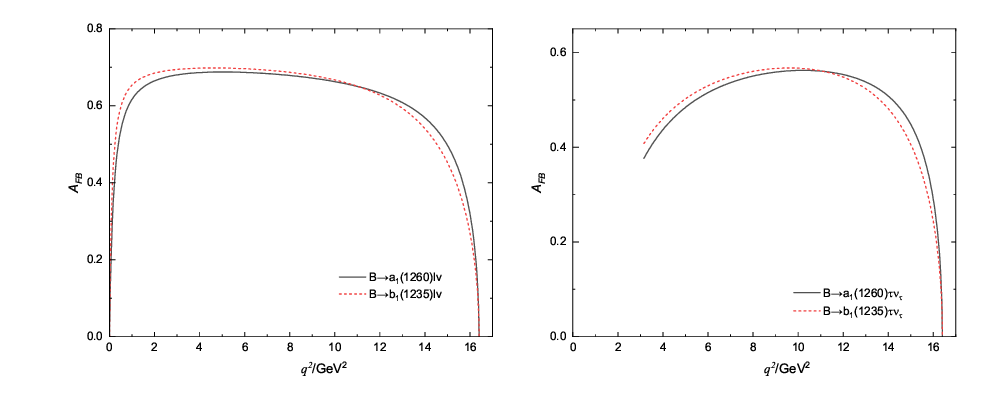}
\caption{Forward--backward asymmetry \(A_{\rm FB}(q^2)\) for the decays
\(\bar B^0\to a_1^+(1260)\ell^-\bar\nu_\ell\) and
\(\bar B^0\to b_1^+(1235)\ell^-\bar\nu_\ell\). Left: \(e/\mu\); right: \(\tau\).}
\label{fig:user_angular_polarization_5}
\end{figure}

\begin{figure}[!htbp]
\centering
\includegraphics[width=0.72\textwidth,keepaspectratio]{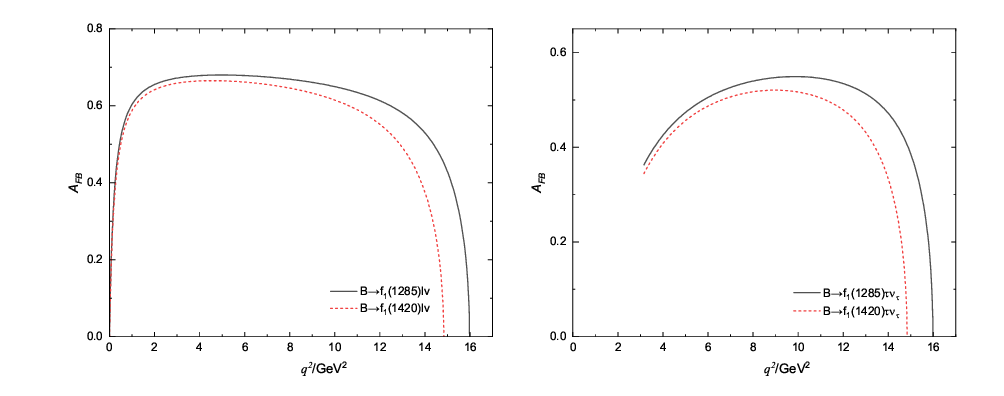}
\caption{Forward--backward asymmetry \(A_{\rm FB}(q^2)\) for the decays
\(B^-\to f_1(1285)\ell^-\bar\nu_\ell\) and
\(B^-\to f_1(1420)\ell^-\bar\nu_\ell\). Left: \(e/\mu\); right: \(\tau\).}
\label{fig:user_angular_polarization_6}
\end{figure}

\begin{figure}[!htbp]
\centering
\includegraphics[width=0.72\textwidth,keepaspectratio]{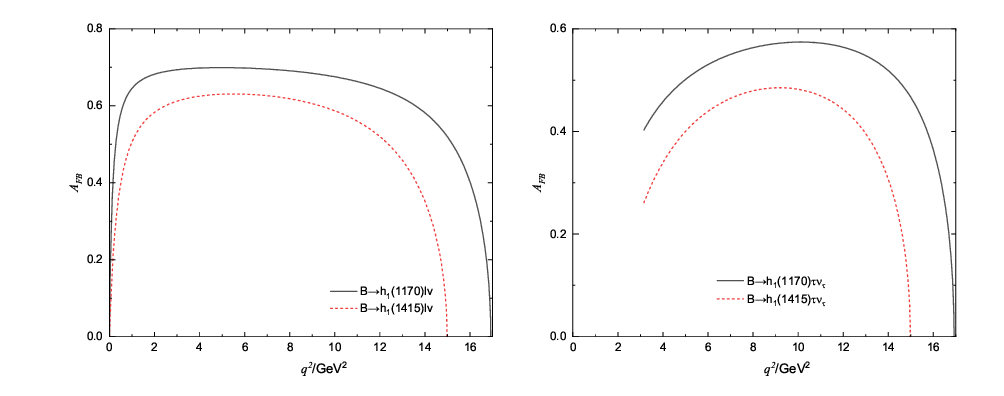}
\caption{Forward--backward asymmetry \(A_{\rm FB}(q^2)\) for the decays
\(B^-\to h_1(1170)\ell^-\bar\nu_\ell\) and
\(B^-\to h_1(1415)\ell^-\bar\nu_\ell\). Left: \(e/\mu\); right: \(\tau\).}
\label{fig:user_angular_polarization_7}
\end{figure}

\begin{figure}[!htbp]
\centering
\includegraphics[width=0.72\textwidth,keepaspectratio]{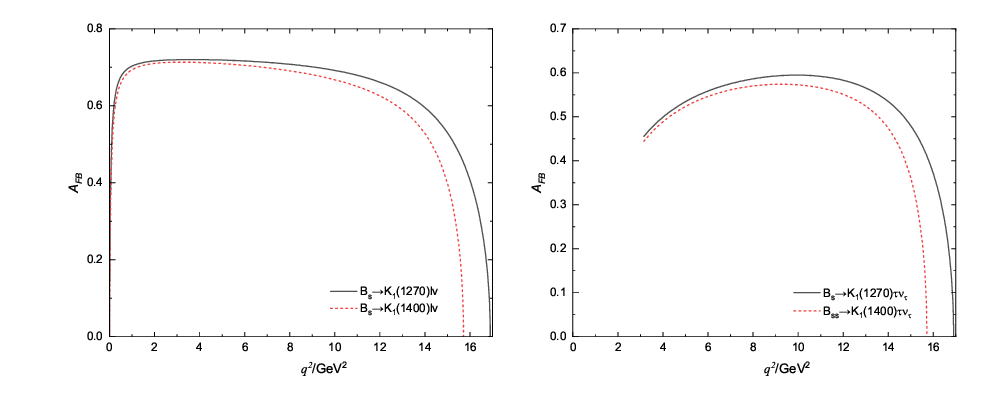}
\caption{Forward--backward asymmetry \(A_{\rm FB}(q^2)\) for the decays
\(\bar B_s^0\to K_1^+(1270)\ell^-\bar\nu_\ell\) and
\(\bar B_s^0\to K_1^+(1400)\ell^-\bar\nu_\ell\). Left: \(e/\mu\); right: \(\tau\).}
\label{fig:user_angular_polarization_8}
\end{figure}

Figures~\ref{fig:user_angular_polarization_5}--\ref{fig:user_angular_polarization_8}
show the \(q^2\) dependence of the forward--backward asymmetry.
For light leptons, the asymmetries are positive over most of the
physical region because \(|H_-|\) is larger than \(|H_+|\).
In the \(\tau\) modes, the lepton-mass terms, including the interference
between \(H_0\) and \(H_t\), modify the asymmetry.

The sensitivity of these observables to the mixing angles motivates
a closer examination of mixing and interference.

\FloatBarrier

\subsection{Mixing effects and interference}
\label{sec:mixing_angle_branching}
\label{sec:ratio_mixing_angle}

Table~\ref{tab:partner_ratio_literature} shows a pronounced hierarchy in the widths for \(\Fp\) and \(\Hp\), whereas the two widths for \(\Kp\) are comparable in our calculation. These differences may arise from axial-vector mixing. To clarify their origin, we examine how the mixing angles and interference between the contributions from the basis states affect the decay widths and branching fractions.

Using the state-mixing relation in Eq.~\eqref{eq:generic_state_mixing},
the helicity amplitude for a mixed state
\(|F\rangle=c_X|X\rangle+c_Y|Y\rangle\) is
\begin{equation}
H_\lambda(\theta,q^2)=c_X(\theta)\widehat H_\lambda^X(q^2)
+c_Y(\theta)\widehat H_\lambda^Y(q^2).
\end{equation}
For the \(f_1\) and \(h_1\) systems, \(X\) denotes the singlet and \(Y\) the octet. For the \(K_1\) system, \(X=K_{1A}\) and \(Y=K_{1B}\). The mixing coefficients
\(c_X,c_Y\) and the mass factors entering the helicity amplitudes
\(\widehat H_\lambda^{X,Y}\) associated with the basis states follow Sec.~\ref{subsec:mixing}.
Neglecting the light-lepton masses, we obtain
\begin{equation}
\Gamma(\theta)=\Gamma_X+\Gamma_Y+\Gamma_{\rm int}.
\label{eq:interference_quadratic_decomposition}
\end{equation}
The diagonal contributions from the basis states \(X\) and \(Y\) are \(\Gamma_X=c_X^2Q_{XX}\) and \(\Gamma_Y=c_Y^2Q_{YY}\), respectively, while their interference contributes \(\Gamma_{\rm int}=2c_Xc_YQ_{XY}\). All three terms describe the same mixed final state \(F\) and therefore use the same mass \(m_F\), kinematic factors and integration limits. For \(i,j\in\{X,Y\}\), Eq.~\eqref{eq:total_differential_width_massless} gives
\begin{equation}
Q_{ij}=\frac{G_F^2|V_{ub}|^2}{192\pi^3m_{B_q}^3}
\int_0^{q_{\max}^2}\!dq^2\,q^2\sqrt{\lambda(q^2)}
\sum_{h=+,-,0}\operatorname{Re}\!\left[\widehat H_h^i(q^2)\widehat H_h^{j*}(q^2)\right].
\label{eq:interference_integral_definition}
\end{equation}
Here \(q_{\max}^2=(m_{B_q}-m_F)^2\), \(\lambda(q^2)=(m_{B_q}^2+m_F^2-q^2)^2-4m_{B_q}^2m_F^2\), and \(h\) labels the helicity.

We define the interference parameter as
\begin{equation}
\kappa=\frac{\Gamma_{\rm int}}{\Gamma_X+\Gamma_Y}.
\label{eq:interference_parameter}
\end{equation}
It follows that \(\Gamma=(1+\kappa)(\Gamma_X+\Gamma_Y)\). Thus \(\kappa>0\) corresponds to constructive interference and \(\kappa<0\) to destructive interference. Table~\ref{tab:heavy_interference_decomposition} shows that interference enhances the widths for
\(\Bf{f_1(1285)}\), \(\Bf{h_1(1170)}\) and \(\Ks{1270}\), but suppresses those for \(\Bf{f_1(1420)}\), \(\Bf{h_1(1415)}\) and \(\Ks{1400}\).

\begin{table}[!htbp]
\centering
\caption{Decay widths and interference contributions for \(B_{(s)}\to A\ell^-\bar\nu_\ell\) channels (\(\ell=e,\mu\)). Widths are in units of \(10^6\,\mathrm{s}^{-1}\).}
\label{tab:heavy_interference_decomposition}
\small
\renewcommand{\arraystretch}{1.18}
\setlength{\tabcolsep}{5pt}
\begin{tabular}{@{}lrrrr@{}}
\hline\hline
Decay channel
& \multicolumn{1}{c}{\(\Gamma_X+\Gamma_Y\)}
& \multicolumn{1}{c}{\(\Gamma_{\rm int}\)}
& \multicolumn{1}{c}{\(\Gamma\)}
& \multicolumn{1}{c}{\(\kappa\)} \\
\hline
\(B^-\to f_1(1285)\ell^-\bar\nu_\ell\) & \(64.545\) & \(36.180\) & \(100.725\) & \(56.1\%\) \\
\(B^-\to f_1(1420)\ell^-\bar\nu_\ell\) & \(35.917\) & \(-31.377\) & \(4.540\) & \(-87.4\%\) \\
\addlinespace[2pt]
\(B^-\to h_1(1170)\ell^-\bar\nu_\ell\) & \(21.483\) & \(14.279\) & \(35.762\) & \(66.5\%\) \\
\(B^-\to h_1(1415)\ell^-\bar\nu_\ell\) & \(11.097\) & \(-10.636\) & \(0.461\) & \(-95.8\%\) \\
\addlinespace[2pt]
\(\bar B_s^0\to K_1^+(1270)\ell^-\bar\nu_\ell\) & \(130.366\) & \(81.360\) & \(211.727\) & \(62.4\%\) \\
\(\bar B_s^0\to K_1^+(1400)\ell^-\bar\nu_\ell\) & \(219.459\) & \(-64.831\) & \(154.629\) & \(-29.5\%\) \\
\hline\hline
\end{tabular}
\end{table}

At the ideal mixing angle
\(\theta_{\rm id}=\arctan(1/\sqrt{2})\simeq35.3^\circ\)~\cite{ChengMixing2012,KangEtAl2018},
the heavier states in the \(f_1\) and \(h_1\) pairs have a
pure \(s\bar s\) flavor configuration.
In the spectator approximation, the \(b\) quark in the initial
\(B^-(b\bar u)\) meson undergoes the weak flavor-changing transition
\(b\to u\), while the spectator antiquark \(\bar u\) does not
participate directly in the weak transition and retains its flavor.
Consequently, this decay mechanism directly produces the \(u\bar u\)
component of the final-state meson rather than the \(s\bar s\) component.
As the mixing angle approaches the ideal mixing angle, the nonstrange
components of \(f_1(1420)\) and \(h_1(1415)\) become small, leading to
a strong suppression of the corresponding semileptonic decay widths.

\FloatBarrier

\begin{figure}[!htbp]
\centering
\includegraphics[width=0.72\textwidth,keepaspectratio]{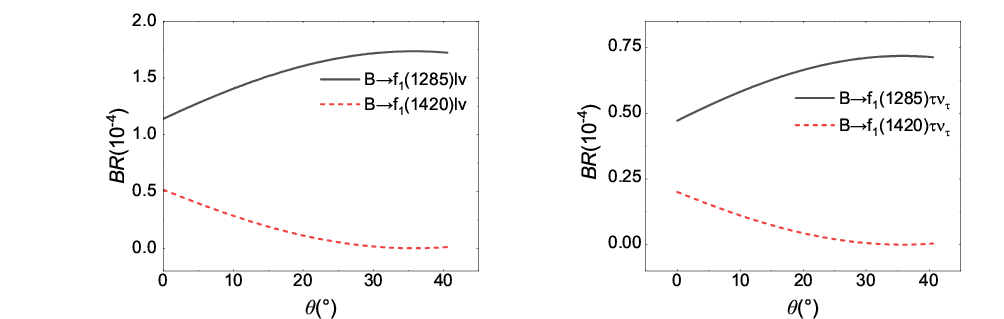}
\caption{Branching fractions for the decays
\(B^-\to f_1(1285)\ell^-\bar\nu_\ell\) and
\(B^-\to f_1(1420)\ell^-\bar\nu_\ell\) as functions of the mixing angle
\(\theta_{f_1}\). Left: \(e/\mu\); right: \(\tau\).}
\label{fig:user_branching_angle_1}
\end{figure}

\begin{figure}[!htbp]
\centering
\includegraphics[width=0.72\textwidth,keepaspectratio]{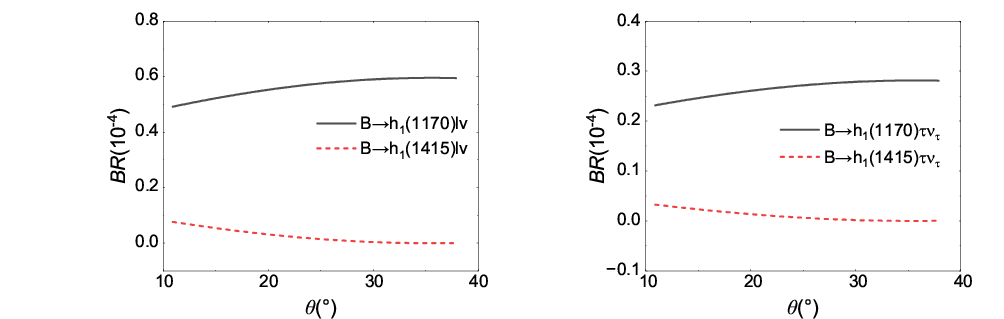}
\caption{Branching fractions for the decays
\(B^-\to h_1(1170)\ell^-\bar\nu_\ell\) and
\(B^-\to h_1(1415)\ell^-\bar\nu_\ell\) as functions of the mixing angle
\(\theta_{h_1}\). Left: \(e/\mu\); right: \(\tau\).}
\label{fig:user_branching_angle_2}
\end{figure}

\begin{figure}[!htbp]
\centering
\includegraphics[width=0.72\textwidth,keepaspectratio]{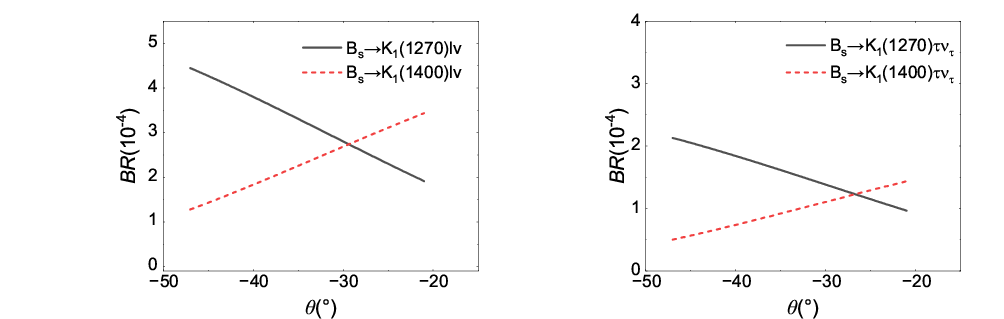}
\caption{Branching fractions for the decays
\(\bar B_s^0\to K_1^+(1270)\ell^-\bar\nu_\ell\) and
\(\bar B_s^0\to K_1^+(1400)\ell^-\bar\nu_\ell\) as functions of the
mixing angle \(\theta_K\). Left: \(e/\mu\); right: \(\tau\).}
\label{fig:user_branching_angle_3}
\end{figure}

To examine how mixing affects the branching fractions, we vary each
mixing angle while keeping the other inputs at their central values.
Figures~\ref{fig:user_branching_angle_1}--\ref{fig:user_branching_angle_3}
show the branching fractions as functions of the mixing angles, in
units of \(10^{-4}\). The black solid and red dashed curves correspond
to the lighter and heavier final states, respectively. We write \(\theta_{3P_1}=\theta_{f_1}\) and \(\theta_{1P_1}=\theta_{h_1}\).

As shown in Figs.~\ref{fig:user_branching_angle_1} and
\ref{fig:user_branching_angle_2}, the branching fractions for
\(B^-\to f_1(1420)\ell^-\bar\nu_\ell\) and
\(B^-\to h_1(1415)\ell^-\bar\nu_\ell\) approach their minima near
ideal mixing, for both the light-lepton and \(\tau\) modes.

In contrast, Fig.~\ref{fig:user_branching_angle_3} shows that the
branching fractions for \(\bar B_s^0\to K_1^+(1270)\ell^-\bar\nu_\ell\)
and \(\bar B_s^0\to K_1^+(1400)\ell^-\bar\nu_\ell\) become equal at
\(\theta_K\simeq-29.4^\circ\) for the light-lepton modes and at
\(\theta_K\simeq-26.7^\circ\) for the \(\tau\) mode. For each lepton
mode, the branching fraction for the \(K_1(1270)\) channel is larger
below the corresponding crossing angle and smaller above it. The two
crossing angles differ because the \(\tau\)-lepton mass changes the
integration range in \(q^2\) and the relative weights of the helicity
contributions.

\begin{figure}[!htbp]
\centering
\includegraphics[width=0.90\textwidth,keepaspectratio]{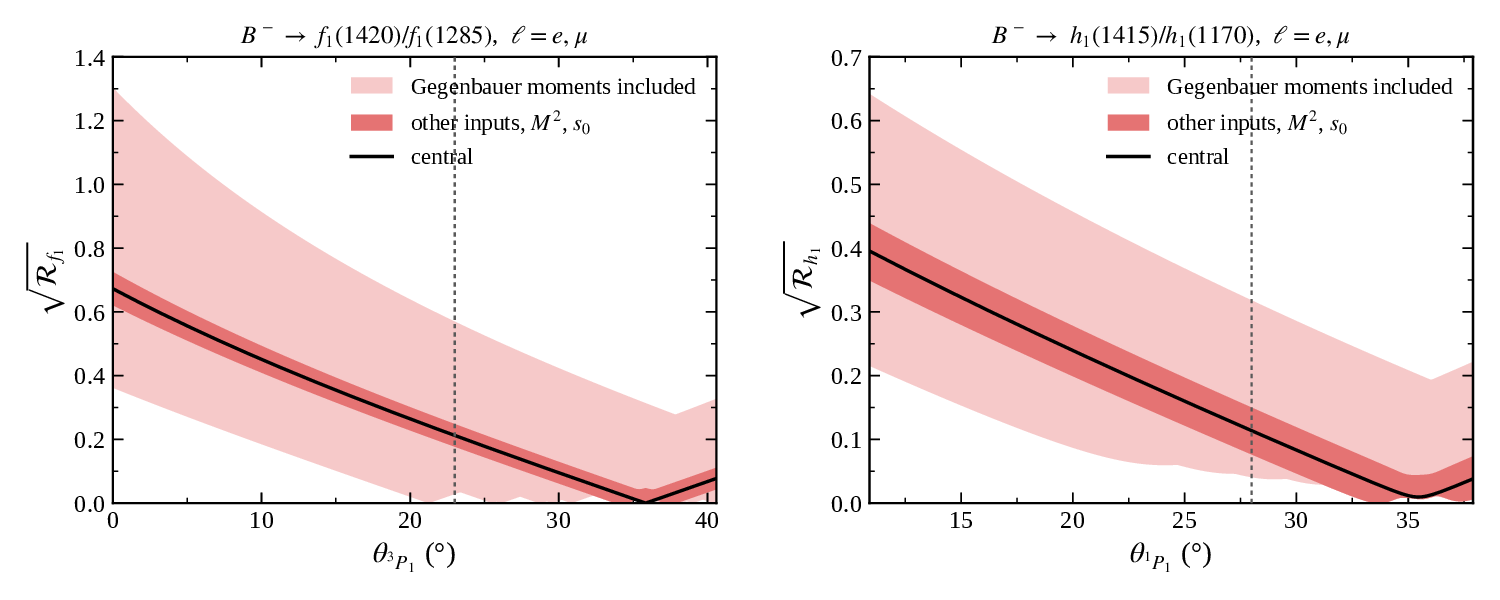}
\caption{\(\sqrt{\mathcal R_{f_1}}\) and \(\sqrt{\mathcal R_{h_1}}\) versus \(\theta_{3P_1}\) (left) and \(\theta_{1P_1}\) (right), respectively. The solid curves show the central predictions, and the vertical dotted lines mark the central mixing angles.}
\label{fig:ratio_angle}
\end{figure}

The suppression near ideal mixing also suggests a simple relation
between the width ratios defined in Eq.~\eqref{eq:direct_partner_ratio_scan}
and the mixing angles. For the $f_1$ and $h_1$ systems, neglecting
differences in the underlying form factors and
kinematics, the transition matrix elements scale with the nonstrange flavor
coefficients implied by Eqs.~\eqref{eq:f1_mixing} and
\eqref{eq:h1_mixing}, \(\sin(\theta_{\rm id}-\theta)\) for the heavier state and
\(\cos(\theta_{\rm id}-\theta)\) for the lighter state. Hence,
\begin{equation}
\sqrt{\mathcal R}\simeq |\tan(\theta_{\rm id}-\theta)|,
\end{equation}
where \(\theta=\theta_{3P_1}\) for \(f_1\) and \(\theta=\theta_{1P_1}\)
for \(h_1\). At each mixing angle in Fig.~\ref{fig:ratio_angle}, we vary
the continuum threshold \(s_0\) from \(32\) to \(34~\mathrm{GeV}^2\)
for both \(B^-\) decay pairs. Both uncertainty bands include this
variation.

At the central mixing angles, this approximation gives ratios of
\(0.047\) and \(0.016\) for \(f_1\) and \(h_1\), close to the calculated
values of \(0.045\) and \(0.013\), respectively. The central curves
reach their minima at \(35.8^\circ\) and \(35.5^\circ\), respectively,
close to the ideal mixing angle.

\FloatBarrier

\subsection{Sensitivity to input parameters}
\label{sec:joint_lcda_sensitivity}
\label{sec:su3_lcda_switch_off}

The uncertainty bands in Fig.~\ref{fig:ratio_angle} significantly broaden when the Gegenbauer moments are varied. To identify the main sources of uncertainty in \(\mathcal R\), we vary the inputs
individually and combine the resulting shifts within each
group. Table~\ref{tab:partner_ratio_param_errors} gives the contributions
from the Gegenbauer moments, the other hadronic inputs, and the Borel
parameter \(M^2\). The other hadronic inputs include the \(b\)-quark mass, the light-quark masses, the decay constants \(f_B\) and \(f_{B_s}\), and the masses and transverse decay constants of the axial-vector basis states. We fix the mixing angles at their
central values and set \(s_0=33~\mathrm{GeV}^2\) for \(B\) decays
and \(32~\mathrm{GeV}^2\) for \(B_s\) decays.

\begin{table}[!htbp]
\centering
\caption{The width ratios \(\mathcal R\) for \(B_{(s)}\to A\lqf\) (\(\ell=e,\mu\)) at fixed mixing angles and their uncertainties from Gegenbauer moments, other hadronic inputs, and the Borel parameter \(M^2\). The heavier state is listed first.}
\label{tab:partner_ratio_param_errors}
\footnotesize
\renewcommand{\arraystretch}{1.22}
\setlength{\tabcolsep}{3pt}
\begin{tabular}{@{}ccccc@{}}
\hline\hline
Process & \(\mathcal R\) & \shortstack{Gegenbauer\\moments} & \shortstack{Other hadronic\\inputs} & \shortstack{Borel parameter\\\(M^2\)} \\
\hline
\(\Bf{f_1(1420,1285)}\) & 0.04507 & \(^{+0.15156}_{-0.05461}\) & \(^{+0.01614}_{-0.01397}\) & \(^{+0.01829}_{-0.01488}\) \\
\(\Bf{h_1(1415,1170)}\) & 0.01288 & \(^{+0.04444}_{-0.01525}\) & \(^{+0.00917}_{-0.00699}\) & \(^{+0.00774}_{-0.00769}\) \\
\(\Ks{1400,1270}\) & 0.73032 & \(^{+1.66785}_{-0.82589}\) & \(^{+0.22575}_{-0.22828}\) & \(^{+0.11413}_{-0.21671}\) \\
\hline\hline
\end{tabular}
\end{table}

The Gegenbauer moments give the largest uncertainties in all three
ratios. To test whether the heavier-state width can exceed the lighter-state width, we scan the Gegenbauer moments and mixing angles
within the ranges in Table~\ref{tab:axial_inputs} and
Sec.~\ref{sec:inputs}, respectively, keeping the other inputs fixed.
We use 25, 25 and 53 sets of moments for \(\Fp\), \(\Hp\) and \(\Kp\),
respectively (range corners, central values, and 20 pseudorandom
interior samples), and scan the angles in steps of \(0.2^\circ\),
including their central values. Both widths in each ratio use the same
input set.

In Table~\ref{tab:joint_lcda_angle_sensitivity}, the subscript \(c\) denotes the central mixing angle for each decay pair. We use \(\theta_c=23^\circ\) for \(\Fp\), \(28^\circ\) for \(\Hp\), and \(-34^\circ\) for \(\Kp\). In \(\mathcal R(\theta_c,\boldsymbol a)\) only the Gegenbauer moments \(\boldsymbol a\) vary. In \(\mathcal R(\theta,\boldsymbol a)\) both the angle and the moments vary. The ranges cover only the sampled points.

\begin{table}[!htbp]
\centering
\caption{Sampled width ratios for \(B_{(s)}\to A\lqf\), \(\ell=e,\mu\), with the heavier state listed first. Here \(\theta_c\) is the central mixing angle. The last column gives the maximum sampled interference parameter \(\kappa\) for the heavier state at \(\theta_c\).}
\label{tab:joint_lcda_angle_sensitivity}
\footnotesize
\setlength{\tabcolsep}{3pt}
\renewcommand{\arraystretch}{1.12}
\begin{tabular}{@{}cccc@{}}
\hline\hline
Process & \(\mathcal R(\theta_c,\boldsymbol a)\)
& \(\mathcal R(\theta,\boldsymbol a)\)
& \(\kappa_{\max}\)\\
\hline
\(\Bf{f_1(1420,1285)}\) & \([4.48\times10^{-4},\,0.3244]\) & \([2.13\times10^{-7},\,1.6982]\) & -55.6\% \\
\(\Bf{h_1(1415,1170)}\) & \([0.00171,\,0.1010]\) & \([3.05\times10^{-5},\,0.4115]\) & -76.9\% \\
\(\Ks{1400,1270}\) & \([0.00366,\,2.8799]\) & \([7.57\times10^{-4},\,8.4469]\) & 20.9\% \\
\hline\hline
\end{tabular}
\end{table}

At the central mixing angles, only the strange pair exhibits a reversal of the width ordering when the Gegenbauer moments are varied. This allows \(\Ks{1400}\) to overtake \(\Ks{1270}\) in the sample. The positive maximum of \(\kappa\) shows that interference in \(\Ks{1400}\) can become constructive. Varying the angles as well allows \(\Bf{f_1(1420)}\) to overtake \(\Bf{f_1(1285)}\). In every sampled configuration, \(\Bf{h_1(1415)}\) remains weaker than \(\Bf{h_1(1170)}\). Thus the ordering of the last pair is the most stable of the three within this scan. The sensitivity of the $f_1$ and $h_1$ width ratios to the Gegenbauer moments limits the extraction of the mixing angles from these ratios alone.

\FloatBarrier

Given the strong dependence of \(\mathcal R_{K_1}\) on the Gegenbauer
moments, we examine three moments that vanish in the
\(SU(3)\) flavor-symmetry limit: \(a_0^\perp(K_{1A})=-0.27\),
\(a_2^\perp(K_{1A})=-0.02\), and
\(a_1^\perp(K_{1B})=-0.30\)~\cite{Yang2007,Yang2008}.
At \(\theta_K=-34^\circ\), we set selected moments to zero while keeping
the other inputs fixed. Tables~\ref{tab:su3_lcda_basis_ff} and~\ref{tab:su3_lcda_width_interference} give the resulting basis-state
form factors at \(q^2=0\) and the light-lepton widths, respectively.
Here \(\Gamma_{1270}\) and \(\Gamma_{1400}\) denote the widths for
\(\bar B_s^0\to K_1^+(1270)\ell^-\bar\nu_\ell\) and
\(\bar B_s^0\to K_1^+(1400)\ell^-\bar\nu_\ell\), respectively, and
\(\kappa_{1270}\) and \(\kappa_{1400}\) are the corresponding interference parameters defined in Eq.~\eqref{eq:interference_parameter}.

\begin{table}[!htbp]
\centering
\caption{Form factors for \(\bar B_s^0\to K_{1A}^+,K_{1B}^+\) at \(q^2=0\) with selected Gegenbauer moments set to zero.}
\label{tab:su3_lcda_basis_ff}
\small
\renewcommand{\arraystretch}{1.2}
\setlength{\tabcolsep}{6pt}
\begin{tabular}{@{}lcrrr@{}}
\hline\hline
Transition & LCDA inputs
& \multicolumn{1}{c}{\(A_1(0)\)}
& \multicolumn{1}{c}{\(A_2(0)\)}
& \multicolumn{1}{c}{\(A_0(0)\)} \\
\hline
\(\bar B_s^0\to K_{1A}^+\) & Central & \(0.881\) & \(0.513\) & \(0.057\) \\
\(\bar B_s^0\to K_{1A}^+\) & \(a_0^\perp=0\) & \(0.788\) & \(0.460\) & \(0.049\) \\
\(\bar B_s^0\to K_{1A}^+\) & \(a_0^\perp=a_2^\perp=0\) & \(0.773\) & \(0.450\) & \(0.049\) \\
\addlinespace[2pt]
\(\bar B_s^0\to K_{1B}^+\) & Central & \(-0.106\) & \(-0.060\) & \(-0.009\) \\
\(\bar B_s^0\to K_{1B}^+\) & \(a_1^\perp=0\) & \(-0.416\) & \(-0.245\) & \(-0.013\) \\
\hline\hline
\end{tabular}
\end{table}

\begin{table}[!htbp]
\centering
\caption{Widths and interference in \(\Kp\) for \(\ell=e,\mu\) with selected Gegenbauer moments set to zero. Widths are in \(10^6\,\mathrm{s}^{-1}\).}
\label{tab:su3_lcda_width_interference}
\footnotesize
\renewcommand{\arraystretch}{1.18}
\setlength{\tabcolsep}{3pt}
\begin{tabular}{@{}lrrrrr@{}}
\hline\hline
LCDA inputs
& \multicolumn{1}{c}{\(\Gamma_{1270}\)}
& \multicolumn{1}{c}{\(\Gamma_{1400}\)}
& \multicolumn{1}{c}{\(\mathcal R_{K_1}\)}
& \(\kappa_{1270}\) & \multicolumn{1}{c}{\(\kappa_{1400}\)} \\
\hline
Central & 211.727 & 154.629 & 0.730 & \(62.4\%\) & \(-29.5\%\) \\
\(K_{1A}\): \(a_0^\perp=0\) & 172.816 & 112.226 & 0.649 & \(68.4\%\) & \(-33.4\%\) \\
\(K_{1A}\): \(a_0^\perp=a_2^\perp=0\) & 170.030 & 108.696 & 0.639 & \(69.1\%\) & \(-33.9\%\) \\
\(K_{1B}\): \(a_1^\perp=0\) & 431.970 & 74.730 & 0.173 & \(98.3\%\) & \(-70.3\%\) \\
All three moments zero & 371.467 & 44.326 & 0.119 & \(97.6\%\) & \(-77.4\%\) \\
\hline\hline
\end{tabular}
\end{table}
For all five input choices, interference enhances the width of \(\Ks{1270}\) and suppresses that of \(\Ks{1400}\). Among the three moments, \(a_1^\perp(K_{1B})\) has the largest effect on the widths. Setting \(a_0^\perp(K_{1A})\) to zero changes \(\mathcal R_{K_1}\) from \(0.730\) to \(0.649\); setting both \(a_0^\perp(K_{1A})\) and \(a_2^\perp(K_{1A})\) to zero gives \(0.639\). By contrast, setting \(a_1^\perp(K_{1B})\) to zero reduces the ratio to \(0.173\), and setting all three moments to zero reduces it further to \(0.119\). The changes in the basis-state form factors are shown in Table~\ref{tab:su3_lcda_basis_ff}. Setting \(a_1^\perp(K_{1B})\) to zero increases the magnitudes of the \(K_{1B}\) form factors, consistent with the cancellation discussed in Sec.~\ref{sec:ff}. Both interference effects then become stronger, enhancing the \(K_1(1270)\) width and suppressing the \(K_1(1400)\) width.

\FloatBarrier



\section{Summary and discussion}
\label{sec:summary}

In this work, we have investigated the \(B_{(s)}\to A\) transition form factors and the corresponding semileptonic decays using light-cone sum rules with a chiral interpolating current. At leading order in \(\alpha_s\), the contributions from the two-particle twist-3 LCDAs vanish for the chosen correlation function. Within the leading-twist approximation, the resulting sum rules depend on the transverse LCDAs of the axial-vector mesons. The form factors have been extrapolated to the entire physical \(q^2\) region using a simplified series expansion, and the semileptonic observables have been calculated for eight charged-current decay channels.

At the central values of the input parameters, most branching fractions for the light-lepton modes are of order \(10^{-4}\). For all eight decay channels, the decay widths satisfy
\[
\Gamma_-^{(\ell)}>\Gamma_L^{(\ell)}>\Gamma_+^{(\ell)},
\qquad \ell=e,\mu,\tau.
\]
At these inputs, the longitudinal polarization fractions are below \(0.20\), indicating that transverse polarization dominates the decay width. The larger contribution of \(\Gamma_-\) relative to \(\Gamma_+\) accounts for the positive integrated forward--backward asymmetries in the light-lepton modes.

Our predictions for the longitudinal polarization fractions in the muon modes are systematically smaller than those of Di and Liu~\cite{DiLiu2025} and Zuo et al.~\cite{ZuoEtAl2026}. The longitudinal and transverse rates depend on different combinations of form factors and on their \(q^2\) dependence. Future measurements could help distinguish between these predictions.

For massless light leptons, \(R_A^{(0)}\) ranges from \(0.389\) to \(0.489\) across the eight channels. Retaining the physical muon mass changes these ratios only slightly: \(R_A\) ranges from \(0.390\) to \(0.490\). The values below unity are consistent with universal charged-current couplings once the \(\tau\)-lepton mass is taken into account.

We have further investigated the effects of mixing of axial-vector mesons on the semileptonic decay widths. For \(\Fp\), \(\Hp\), and \(\Kp\) in the light-lepton modes (\(\ell=e,\mu\)), the heavier-to-lighter decay width ratios are
\[
\mathcal R_{f_1}=0.045,\qquad
\mathcal R_{h_1}=0.013,\qquad
\mathcal R_{K_1}=0.730.
\]
All three ratios are below unity. For \(\Fp\) and \(\Hp\), constructive interference enhances the lighter-state width, while destructive interference near ideal mixing strongly suppresses \(\Bf{f_1(1420)}\) and \(\Bf{h_1(1415)}\). For \(\Kp\), the sum \(\Gamma_X+\Gamma_Y\) is larger for the heavier state. Interference reverses this ordering by enhancing \(\Ks{1270}\) and suppressing \(\Ks{1400}\).

The Gegenbauer moments give the largest uncertainties in all three ratios in Table~\ref{tab:partner_ratio_param_errors}. In the joint scan of the mixing angles and Gegenbauer moments, the decay width of \(\Bf{h_1(1415)}\) remains smaller than that of \(\Bf{h_1(1170)}\) throughout the sampled parameter space. In contrast, the width ordering can be reversed for \(\Fp\) and \(\Kp\).

Among the three Gegenbauer moments associated with \(SU(3)\) flavor-symmetry breaking in the \(K_1\) system, \(a_1^\perp(K_{1B})\) has the largest impact on \(\mathcal R_{K_1}\). Setting this moment to zero while keeping the remaining inputs at their central values reduces \(\mathcal R_{K_1}\) from \(0.730\) to \(0.173\). Setting all three moments to zero reduces \(\mathcal R_{K_1}\) further to \(0.119\). The changes in the widths reflect stronger constructive interference in \(\Ks{1270}\) and stronger destructive interference in \(\Ks{1400}\).

The present analysis is performed at leading order in \(\alpha_s\) and at leading twist. Higher-order perturbative corrections and higher-twist contributions deserve further investigation, particularly for the decays \(\Bf{f_1(1420)}\) and \(\Bf{h_1(1415)}\), in which the contributions from the two basis states nearly cancel. More precise determinations of the LCDAs of axial-vector mesons would help reduce the theoretical uncertainties and improve the extraction of mixing angles from semileptonic decay width ratios. Future measurements of the branching fractions, polarization fractions, and decay widths of the two mixed states would provide complementary information on the mixing properties and internal structure of light axial-vector mesons.


\clearpage
\appendix
\renewcommand{\thetable}{\thesection\arabic{table}}
\renewcommand{\theHtable}{appendix.\thesection.\arabic{table}}


\section{\texorpdfstring{Form factors for \(b\to s\) transitions at \(q^2=0\)}{Form factors for b to s transitions at q squared = 0}}
\label{app:formfactor_results}
\setcounter{table}{0}

Table~\ref{tab:additional_bs_ff} gives the maximum-recoil form factors for six \(b\to s\) transitions. We follow Sec.~\ref{sec:uncertainty_prescription} for the three uncertainties, keeping \(s_0\) and the physical final-state masses fixed.

\begin{center}
\begin{minipage}{\linewidth}
\centering
\captionof{table}{Selected \(b\to s\) form factors at \(q^2=0\). Uncertainties are from hadronic inputs, mixing angles, and Borel parameters, in that order.}
\label{tab:additional_bs_ff}
\small
\renewcommand{\arraystretch}{1.12}
\setlength{\tabcolsep}{5pt}
\begin{tabular}{@{}lcc@{}}
\hline\hline
Transition & Form factor & Value \\
\hline
\(\bar B_s^0\to f_1(1285)\) & \(A_1(0)\) & \(0.143^{+0.146}_{-0.145}{}^{+0.258}_{-0.215}{}^{+0.011}_{-0.010}\) \\[0.8pt]
 & \(A_2(0)\) & \(0.084^{+0.087}_{-0.086}{}^{+0.152}_{-0.126}{}^{+0.007}_{-0.007}\) \\[0.8pt]
 & \(A_0(0)\) & \(0.009^{+0.010}_{-0.011}{}^{+0.018}_{-0.015}{}^{+0.001}_{-0.001}\) \\[0.8pt]
 & \(A(0)\) & \(0.084^{+0.087}_{-0.086}{}^{+0.152}_{-0.126}{}^{+0.007}_{-0.007}\) \\
\addlinespace[2pt]
\(\bar B_s^0\to f_1(1420)\) & \(A_1(0)\) & \(-0.714^{+0.226}_{-0.239}{}^{+0.115}_{-0.015}{}^{+0.012}_{-0.016}\) \\[0.8pt]
 & \(A_2(0)\) & \(-0.391^{+0.129}_{-0.141}{}^{+0.063}_{-0.008}{}^{+0.007}_{-0.010}\) \\[0.8pt]
 & \(A_0(0)\) & \(-0.056^{+0.024}_{-0.015}{}^{+0.009}_{-0.001}{}^{+0.001}_{-0.001}\) \\[0.8pt]
 & \(A(0)\) & \(-0.391^{+0.129}_{-0.141}{}^{+0.063}_{-0.008}{}^{+0.007}_{-0.010}\) \\
\addlinespace[2pt]
\(\bar B_s^0\to h_1(1170)\) & \(A_1(0)\) & \(-0.047^{+0.086}_{-0.086}{}^{+0.060}_{-0.099}{}^{+0.010}_{-0.013}\) \\[0.8pt]
 & \(A_2(0)\) & \(-0.031^{+0.055}_{-0.056}{}^{+0.038}_{-0.062}{}^{+0.007}_{-0.009}\) \\[0.8pt]
 & \(A_0(0)\) & \(0.001^{+0.005}_{-0.003}{}^{+0.003}_{-0.005}{}^{+0.002}_{-0.001}\) \\[0.8pt]
 & \(A(0)\) & \(-0.031^{+0.055}_{-0.056}{}^{+0.038}_{-0.062}{}^{+0.007}_{-0.009}\) \\
\addlinespace[2pt]
\(\bar B_s^0\to h_1(1415)\) & \(A_1(0)\) & \(0.366^{+0.162}_{-0.146}{}^{+0.003}_{-0.031}{}^{+0.012}_{-0.009}\) \\[0.8pt]
 & \(A_2(0)\) & \(0.203^{+0.097}_{-0.085}{}^{+0.002}_{-0.018}{}^{+0.007}_{-0.005}\) \\[0.8pt]
 & \(A_0(0)\) & \(0.026^{+0.005}_{-0.012}{}^{+0.000}_{-0.001}{}^{+0.000}_{-0.001}\) \\[0.8pt]
 & \(A(0)\) & \(0.203^{+0.097}_{-0.085}{}^{+0.002}_{-0.018}{}^{+0.007}_{-0.005}\) \\
\addlinespace[2pt]
\(\bar B_d^0\to\bar K_1^0(1270)\) & \(A_1(0)\) & \(-0.745^{+0.335}_{-0.314}{}^{+0.091}_{-0.052}{}^{+0.003}_{-0.016}\) \\[0.8pt]
 & \(A_2(0)\) & \(-0.421^{+0.195}_{-0.189}{}^{+0.051}_{-0.030}{}^{+0.003}_{-0.013}\) \\[0.8pt]
 & \(A_0(0)\) & \(-0.099^{+0.037}_{-0.029}{}^{+0.012}_{-0.007}{}^{+0.007}_{-0.005}\) \\[0.8pt]
 & \(A(0)\) & \(-0.421^{+0.195}_{-0.189}{}^{+0.051}_{-0.030}{}^{+0.003}_{-0.013}\) \\
\addlinespace[2pt]
\(\bar B_d^0\to\bar K_1^0(1400)\) & \(A_1(0)\) & \(0.330^{+0.365}_{-0.344}{}^{+0.166}_{-0.182}{}^{+0.024}_{-0.005}\) \\[0.8pt]
 & \(A_2(0)\) & \(0.173^{+0.193}_{-0.182}{}^{+0.087}_{-0.096}{}^{+0.017}_{-0.005}\) \\[0.8pt]
 & \(A_0(0)\) & \(0.044^{+0.046}_{-0.044}{}^{+0.022}_{-0.024}{}^{+0.006}_{-0.009}\) \\[0.8pt]
 & \(A(0)\) & \(0.173^{+0.193}_{-0.182}{}^{+0.087}_{-0.096}{}^{+0.017}_{-0.005}\) \\
\hline\hline
\end{tabular}
\end{minipage}
\end{center}

At the central mixing angles, the form factors for
\(\bar B_s^0\to f_1(1285)\) and \(\bar B_s^0\to h_1(1170)\)
are suppressed relative to those for their heavier partners because
of destructive singlet--octet interference. For several of the
suppressed form factors, the mixing-angle shifts are comparable to
or larger than the magnitudes of the central values. The
\(\bar B_d^0\to\bar K_1^0(1270),\bar K_1^0(1400)\) results similarly
reflect the mixing of the \(K_{1A}\) and \(K_{1B}\) basis states.


\clearpage



\section{Integrated decay widths}
\label{app:integrated_widths}
\setcounter{table}{0}

To complement the branching fractions in Sec.~\ref{sec:branching},
Table~\ref{tab:integrated_widths} gives the central decay widths \(\Gamma_+\), \(\Gamma_-\) and \(\Gamma_L\), together
with their sum \(\Gamma\), for the eight charged-current channels.
Here and in Table~\ref{tab:total_width_uncertainties}, \(e/\mu\) denotes
the massless-lepton approximation, \(m_e=m_\mu=0\), while the finite
\(\tau\)-lepton mass is retained. The widths are expressed as rates,
with the conversion from GeV to \(\mathrm{s}^{-1}\) made using \(\hbar\).

\begin{center}
\begin{minipage}{\linewidth}
\centering
\captionof{table}{Central values of \(\Gamma_+\), \(\Gamma_-\), \(\Gamma_L\), and \(\Gamma\) for \(B_{(s)}\to A\ell^-\bar\nu_\ell\), in units of \(10^6\,\mathrm{s}^{-1}\).}
\label{tab:integrated_widths}
\scriptsize
\renewcommand{\arraystretch}{1.12}
\setlength{\tabcolsep}{5pt}
\begin{tabular}{@{}lcrrrr@{}}
\hline\hline
Channel & \(\ell\)
& \multicolumn{1}{c}{\(\Gamma_+\)}
& \multicolumn{1}{c}{\(\Gamma_-\)}
& \multicolumn{1}{c}{\(\Gamma_L\)}
& \multicolumn{1}{c}{\(\Gamma\)} \\
\hline
\(\bar B^0\to a_1^+(1260)\) & \(e/\mu\) & 2.782 & 174.642 & 21.841 & 199.265 \\
\(\bar B^0\to a_1^+(1260)\) & \(\tau\) & 1.666 & 72.115 & 10.260 & 84.041 \\
\addlinespace[1pt]
\(\bar B^0\to b_1^+(1235)\) & \(e/\mu\) & 1.430 & 49.255 & 7.079 & 57.764 \\
\(\bar B^0\to b_1^+(1235)\) & \(\tau\) & 0.929 & 23.257 & 3.979 & 28.165 \\
\addlinespace[1pt]
\(B^-\to f_1(1285)\) & \(e/\mu\) & 1.665 & 86.922 & 12.138 & 100.725 \\
\(B^-\to f_1(1285)\) & \(\tau\) & 0.980 & 35.114 & 5.581 & 41.675 \\
\addlinespace[1pt]
\(B^-\to f_1(1420)\) & \(e/\mu\) & 0.102 & 3.797 & 0.641 & 4.540 \\
\(B^-\to f_1(1420)\) & \(\tau\) & 0.057 & 1.429 & 0.278 & 1.764 \\
\addlinespace[1pt]
\(B^-\to h_1(1170)\) & \(e/\mu\) & 0.664 & 31.165 & 3.934 & 35.762 \\
\(B^-\to h_1(1170)\) & \(\tau\) & 0.431 & 14.306 & 2.136 & 16.872 \\
\addlinespace[1pt]
\(B^-\to h_1(1415)\) & \(e/\mu\) & 0.017 & 0.359 & 0.084 & 0.461 \\
\(B^-\to h_1(1415)\) & \(\tau\) & 0.010 & 0.152 & 0.040 & 0.202 \\
\addlinespace[1pt]
\(\bar B_s^0\to K_1^+(1270)\) & \(e/\mu\) & 3.847 & 187.482 & 20.397 & 211.727 \\
\(\bar B_s^0\to K_1^+(1270)\) & \(\tau\) & 2.564 & 89.067 & 11.934 & 103.566 \\
\addlinespace[1pt]
\(\bar B_s^0\to K_1^+(1400)\) & \(e/\mu\) & 2.059 & 138.348 & 14.222 & 154.629 \\
\(\bar B_s^0\to K_1^+(1400)\) & \(\tau\) & 1.245 & 54.787 & 7.080 & 63.113 \\
\hline\hline
\end{tabular}
\end{minipage}
\end{center}

Table~\ref{tab:total_width_uncertainties} reports the uncertainties
in the total widths using the prescription of
Sec.~\ref{sec:uncertainty_prescription}. The Borel parameters are
varied at fixed central \(s_0\), and lifetime uncertainties are not
included. The quoted shifts are sensitivity estimates rather than
statistical confidence intervals or physical bounds; in particular,
a downward quadrature shift larger than the central width does not
imply a negative physical decay width.

\begin{center}
\begin{minipage}{\linewidth}
\centering
\captionof{table}{Total integrated widths (\(10^6\,\mathrm{s}^{-1}\)). Uncertainties are from hadronic inputs, mixing angles (where applicable), and Borel parameters, in that order.}
\label{tab:total_width_uncertainties}
\scriptsize
\renewcommand{\arraystretch}{1.38}
\setlength{\tabcolsep}{5pt}
\begin{tabular}{@{}lcc@{}}
\hline\hline
Channel & \(\ell=e/\mu\) & \(\ell=\tau\) \\
\hline
\(\bar B^0\to a_1^+(1260)\) & \(199.265^{+166.591}_{-123.831}{}^{+39.214}_{-11.615}\) & \(84.041^{+69.113}_{-51.598}{}^{+19.988}_{-6.413}\) \\[1.5pt]
\(\bar B^0\to b_1^+(1235)\) & \(57.764^{+68.691}_{-39.090}{}^{+35.563}_{-6.958}\) & \(28.165^{+32.563}_{-18.203}{}^{+18.024}_{-3.618}\) \\[1.5pt]
\(B^-\to f_1(1285)\) & \(100.725^{+70.303}_{-56.054}{}^{+5.235}_{-31.097}{}^{+14.902}_{-4.432}\) & \(41.675^{+28.423}_{-22.861}{}^{+2.167}_{-12.867}{}^{+7.434}_{-2.413}\) \\[1.5pt]
\(B^-\to f_1(1420)\) & \(4.540^{+10.112}_{-5.577}{}^{+26.968}_{-4.540}{}^{+2.053}_{-1.110}\) & \(1.764^{+3.920}_{-2.161}{}^{+10.476}_{-1.764}{}^{+0.966}_{-0.526}\) \\[1.5pt]
\(B^-\to h_1(1170)\) & \(35.762^{+27.436}_{-18.257}{}^{+0.636}_{-5.716}{}^{+6.041}_{-2.234}\) & \(16.872^{+12.563}_{-8.202}{}^{+0.314}_{-2.724}{}^{+3.058}_{-1.160}\) \\[1.5pt]
\(B^-\to h_1(1415)\) & \(0.461^{+1.527}_{-0.620}{}^{+4.232}_{-0.457}{}^{+0.283}_{-0.246}\) & \(0.202^{+0.545}_{-0.261}{}^{+1.801}_{-0.201}{}^{+0.133}_{-0.114}\) \\[1.5pt]
\(\bar B_s^0\to K_1^+(1270)\) & \(211.727^{+380.685}_{-187.082}{}^{+81.872}_{-85.424}{}^{+61.456}_{-25.984}\) & \(103.566^{+182.744}_{-88.365}{}^{+37.054}_{-39.829}{}^{+32.700}_{-13.490}\) \\[1.5pt]
\(\bar B_s^0\to K_1^+(1400)\) & \(154.629^{+203.992}_{-169.041}{}^{+72.264}_{-70.297}{}^{+43.966}_{-30.400}\) & \(63.113^{+82.844}_{-69.315}{}^{+31.674}_{-30.000}{}^{+19.657}_{-14.073}\) \\
\hline\hline
\end{tabular}
\end{minipage}
\end{center}


\clearpage



\section{SSE parameters for the remaining axial-vector basis states}
\label{app:sse_coefficients}
\setcounter{table}{0}

Complementing Table~\ref{tab:SSE}, Table~\ref{tab:sse_remaining}
presents the quadratic simplified series expansion (SSE) parameters
for the six remaining \(b\to u\) basis-state transitions. In the
parametrization of Eq.~\eqref{eq:SSE}, \(\alpha_0=F^{\mathrm{LCSR}}(0)\)
and the pole masses are fixed, while \(\alpha_1\) and \(\alpha_2\) are
fitted to the LCSR results. The fit-quality measure \(\Delta\), defined
in Eq.~\eqref{eq:SSE_delta}, is below \(1\%\) for all the tabulated fits.

\begin{center}
\begin{minipage}{\linewidth}
\centering
\captionof{table}{Quadratic SSE parameters for the six remaining
\(b\to u\) transitions to axial-vector basis states, evaluated at the
central input values.}
\label{tab:sse_remaining}
\small
\renewcommand{\arraystretch}{1.1}
\setlength{\tabcolsep}{4pt}
\begin{tabular}{@{}lcrrrrr@{}}
\hline\hline
Channel & Form factor & \(\alpha_0\) & \(m_R\) (GeV) & \(\alpha_1\) & \(\alpha_2\) & \(\Delta(\%)\) \\
\hline
\(B^-\to f_1\) & \(A_1\) & 0.444 & 5.325 & 1.807 & -5.162 & 0.032 \\
 & \(A_2\) & 0.248 & 5.325 & -0.624 & -4.005 & 0.146 \\
 & \(A_0\) & 0.059 & 5.740 & 0.017 & -3.194 & 0.417 \\
 & \(A\) & 0.248 & 5.726 & -0.821 & -2.396 & 0.131 \\
\(B^-\to f_8\) & \(A_1\) & 0.321 & 5.325 & 1.311 & -3.767 & 0.032 \\
 & \(A_2\) & 0.178 & 5.325 & -0.450 & -2.896 & 0.146 \\
 & \(A_0\) & 0.043 & 5.740 & 0.010 & -2.308 & 0.410 \\
 & \(A\) & 0.178 & 5.726 & -0.592 & -1.728 & 0.131 \\
\(B^-\to h_1\) & \(A_1\) & -0.213 & 5.325 & -0.670 & 0.946 & 0.010 \\
 & \(A_2\) & -0.124 & 5.325 & 0.387 & -0.651 & 0.034 \\
 & \(A_0\) & -0.022 & 5.740 & 0.005 & 0.649 & 0.166 \\
 & \(A\) & -0.124 & 5.726 & 0.473 & -1.889 & 0.089 \\
\(B^-\to h_8\) & \(A_1\) & -0.154 & 5.325 & -0.449 & 0.814 & 0.001 \\
 & \(A_2\) & -0.082 & 5.325 & 0.286 & -0.742 & 0.046 \\
 & \(A_0\) & -0.019 & 5.740 & 0.031 & 0.337 & 0.104 \\
 & \(A\) & -0.082 & 5.726 & 0.344 & -1.717 & 0.109 \\
\(\bar B_s^0\to K_{1A}^+\) & \(A_1\) & 0.881 & 5.325 & 2.971 & -10.847 & 0.043 \\
 & \(A_2\) & 0.513 & 5.325 & -1.724 & -3.710 & 0.096 \\
 & \(A_0\) & 0.057 & 5.740 & 0.098 & -5.332 & 0.837 \\
 & \(A\) & 0.513 & 5.726 & -2.120 & 1.221 & 0.058 \\
\(\bar B_s^0\to K_{1B}^+\) & \(A_1\) & -0.106 & 5.325 & 0.561 & -2.358 & 0.060 \\
 & \(A_2\) & -0.060 & 5.325 & 0.587 & -9.881 & 0.705 \\
 & \(A_0\) & -0.009 & 5.740 & 0.086 & 0.074 & 0.577 \\
 & \(A\) & -0.060 & 5.726 & 0.589 & -12.448 & 0.933 \\
\hline\hline
\end{tabular}
\end{minipage}
\end{center}


\clearpage


\end{document}